\documentclass[a4paper,11pt]{article}

\usepackage[margin=1in]{geometry}
\usepackage[utf8]{inputenc}

\usepackage{amsmath}
\usepackage{amssymb}
\usepackage{mathtools}
\usepackage{dutchcal}
\usepackage{bm}

\usepackage{graphicx}
\usepackage{caption}
\usepackage{subcaption}
\usepackage{booktabs}
\usepackage{multirow}
\usepackage{placeins}
\usepackage{microtype}
\usepackage[sort&compress,authoryear,round]{natbib}
\usepackage[breaklinks]{hyperref}
\hypersetup{
	unicode,
	colorlinks=true,
	linkcolor=blue,
	filecolor=magenta,
	citecolor=blue,
	urlcolor=blue,
	pdfauthor={Samuel Akatchi Ahizi, Miguel Alfonso Mendez},
	pdftitle={A liquid-resolved SPH framework with lumped vapour modelling for heat-flux-driven phase change and conjugate heat transfer},
}

\title{\LARGE \textbf{A liquid-resolved SPH framework with lumped vapour modelling for heat-flux-driven phase change and conjugate heat transfer}}

\author{
  Samuel Akatchi Ahizi$^{1,2}$\thanks{Corresponding author: samuel.ahizi@vki.ac.be} \and
  Miguel Alfonso Mendez$^{3,1,2}$
}

\date{
\begingroup
\small
\textit{
$^1$ von Karman Institute for Fluid Dynamics, Belgium \\
$^2$ Experimental Aerodynamics and Propulsion Lab, Universidad Carlos III de Madrid, Spain \\
$^3$ SAAS, Universit\'{e} libre de Bruxelles (ULB), Belgium}
\endgroup
}

\begin{document}
\maketitle

\begin{abstract}
This work presents a hybrid Lagrangian framework for simulating slow, heat-flux-driven liquid--vapour phase change at deforming free surfaces.
The liquid flow and conjugate heat transfer at the walls are resolved using weakly compressible smoothed particle hydrodynamics (SPH), while the vapour is described by a lumped thermodynamic model.
An energy balance at the saturated interface determines the phase-change rate.
The resulting mass change is distributed uniformly among the liquid particles, preserving a fixed number of equal-mass particles, with a corrective heat source ensuring consistency in the sensible-energy balance.
The framework is verified through five benchmark cases covering isothermal sloshing, buoyancy-driven channel flow, non-isothermal falling films, wall--ullage heat transfer, and closed-system thermodynamic relaxation.
In the sloshing benchmark, estimating free-surface area from local tangential particle density reduces the mean area-estimation error from 51\% to 0.3\%.
In the evaporating-film benchmark, the predicted liquid mass agrees with the transient one-dimensional solution to within an RMS deviation of 0.17\% of the initial liquid mass.
Finally, the framework is assessed against a liquid-nitrogen tank experiment comprising self-pressurisation, active pressurisation, and thermal relaxation.
The baseline simulation, with uncorrected natural-convection correlations, underestimates the final pressure by 5.1~kPa; assimilating the measured pressure and the reconstructed mean vapour temperature into the vapour-side heat-transfer coefficients reproduces both with root-mean-square errors of 0.54~kPa and 0.07~K.

\vspace{7mm}
\end{abstract}

\section{Introduction}
\label{Sec:Intro}
In cryogenic tanks storing liquid hydrogen or liquefied natural gas (LNG), heat ingress drives evaporation and tank self-pressurisation \citep{barsi_kassemi_2008,alghafri_2022,barreiro_2026}.
Venting limits pressure rise but loses fuel through boil-off \citep{morales_ospino_2023,alghafri_2022}.
Heat ingress also stratifies the liquid, creating a warm layer between the interface and the subcooled bulk \citep{barreiro_2026}.

Vehicle-induced sloshing disrupts this stratification, bringing subcooled liquid to the interface and promoting vapour condensation.
The resulting pressure drop can be rapid \citep{ludwig_2013,grotle_2017,AHIZI2026,MARQUES_scaling}.
In ships with low-pressure LNG fuel systems, tank pressure drives fuel to the engines; a substantial pressure drop can therefore shut them down \citep{grotle_2017}.
Safe tank design and operation require predicting how heat ingress and sloshing alter interfacial heat and mass transfer---and, consequently, tank pressure.

Smoothed particle hydrodynamics (SPH) is well suited to high-fidelity simulation of moving-interface flows: the free surface deforms naturally with particle motion, and the method maps efficiently to GPU architectures \citep{Monaghan_2005_review,DOMINGUEZ2022867}.
SPH has been used extensively for solid--liquid phase change \citep{MONAGHAN2005,tarwidi_stefan}, but liquid--vapour phase change remains less explored and poses additional numerical challenges, particularly because of the large density ratio between the phases \citep{vargas_sigalotti,cukrov_2025}.

Existing SPH formulations for liquid--vapour phase change follow two broad strategies.
The first uses a common equation of state (EoS) for both phases, allowing phase change to emerge as particle thermodynamic states evolve.
Studies have used the van der Waals EoS \citep{Sigalotti_2015,troconis_2023} and the Peng--Robinson EoS \citep{ray_2017,yang_sph_2019}.
This approach avoids an explicit mass-transfer closure but requires very fine particle spacing to resolve steep interfacial density gradients \citep{diaz-damacillo_smoothed_2023}.
Consequently, it has been applied mainly to canonical, short-duration test cases \citep{vargas_sigalotti}.

The second strategy retains distinct liquid and vapour particles and represents phase change with an explicit mass-transfer closure.
The appropriate closure depends on the governing mechanism.
For droplet evaporation and combustion, SPH formulations commonly model diffusion-driven evaporation by tracking vapour concentration gradients in a surrounding carrier gas \citep{wang_combustion,yang_kong_2017,xiao_particles}.
This approach does not transfer directly to cryogenic self-pressurisation, where a liquid exchanges mass with its pure vapour at a rate controlled by interfacial heat flux.
Other SPH formulations use kinetic-theory closures based on the Hertz--Knudsen relation \citep{shah_volkov_2019,calderon_sanchez_sloshing}, as do Eulerian frameworks \citep{KASSEMI2016}.
These closures require problem-dependent accommodation coefficients that may need empirical calibration.
Yet for tank self-pressurisation with a flat interface, predictions are nearly independent of this coefficient \citep{KASSEMI2016,fernandes_2025}.
This suggests that phase change is limited by heat transfer to an interface that remains close to saturation.
Energy-balance closures are therefore suited to this regime: they derive the mass-transfer rate from the net heat supplied to the interface and the latent heat, avoiding fitted accommodation coefficients while assuming local thermodynamic equilibrium at the interface \citep{duan_2020,DAS2015,han_2024,malan_2021,barreiro_2026,cantiani_ale_2026}.
Their accuracy depends on how interfacial heat fluxes are evaluated \citep{kharangate_2017,fernandes_2025}.

Multiphase SPH must also account for mass or volume changes in interfacial particles during phase change.
Proposed strategies include continuous mass redistribution \citep{li_2022}, particle generation \citep{duan_2020,DAS2015}, and dynamic particle splitting or merging \citep{yang_kong_2017,han_2024}.
These methods add computational cost and can produce non-physical interface oscillations \citep{cukrov_2025,duan_2020}.
An alternative is to resolve flow and heat transport in the liquid while representing the vapour with bulk thermodynamic variables.

In SPH models of aircraft fuel jettison \citep{macleod_2024} and laser-induced recoil pressure \citep{shah_volkov_2019,luthi_2023}, the influence of an unresolved gas is represented through forces or boundary conditions applied to the liquid particles.
In cryogenic fuel storage, resolving the liquid temperature field is essential to capture the effects of stratification and mixing on phase change.
The vapour can be treated as a homogeneous volume, as in lumped self-pressurisation models \citep{panzarella_kassemi_2003,marques_2024}.
The lumped vapour model is coupled to the resolved liquid through heat and mass exchange at the free surface.
This approach was developed for mesh-based solvers, including finite-element solvers with a deformable free surface \citep{panzarella_kassemi_2003,panzarella_kassemi_2005} and finite-volume solvers with a stationary interface or a fixed vapour volume \citep{barsi_kassemi_2008,shuang_liu_2019}.
These models hold the bulk vapour at saturation.
In \citet{panzarella_kassemi_2005}, \citet{barsi_kassemi_2008} and \citet{shuang_liu_2019}, the phase volumes also remain fixed during evaporation.
More recently, \citet{calderon_sanchez_sloshing} adapted this approach to SPH using a Hertz--Knudsen closure and inserting or removing interfacial particles.
Their model holds the interface at saturation and estimates the interfacial heat flux from the difference between the vapour and saturation temperatures over an assumed thermal boundary-layer thickness, without using the resolved liquid temperature field.

In the finite-element formulation of \citet{panzarella_kassemi_2005}, mesh distortion necessitates remeshing and solution interpolation, motivating mesh-free Lagrangian methods for strongly deforming interfaces.
The SPH model of \citet{calderon_sanchez_sloshing} prescribes wall heating but does not resolve conjugate heat transfer.
Volume-of-fluid solvers \citep{welch_wilson_2000,malan_2021,KASSEMI2016,cantiani2026} and arbitrary Lagrangian--Eulerian solvers \citep{cantiani_ale_2026} resolve vapour flow, thermal stratification, and vapour-side interfacial heat flux, but require fine meshes along the interface.
A liquid-resolved Lagrangian model with a lumped vapour avoids both a vapour mesh and interface reconstruction, but must model vapour-side heat transfer at the walls and interface.
To our knowledge, no reviewed SPH formulation combines a resolved liquid, conjugate wall conduction, and a lumped ullage coupled through an energy-balance phase-change closure, while maintaining a fixed number of equal-mass liquid particles.

The correlations used to model vapour-side heat transfer at the walls and the interface remain uncertain in cryogenic tanks, particularly under sloshing \citep{marques_physics_integrated_2026}.
Previous work by our group has used measurements to update uncertain model parameters through a model-based inverse method applied to sloshing experiments \citep{marques_2023}, real-time data assimilation in lumped tank models \citep{marques_2024} and an augmented Kalman filter for parametric sloshing \citep{AHIZI2026}.
Such synchronisation of models with measurements is a step towards physics-based digital twinning \citep{schena_2024,rasheed_2020,kapteyn_2021}.

This work presents a hybrid liquid-resolved Lagrangian framework for simulating slow, heat-flux-driven liquid--vapour phase change at a free surface.
Weakly compressible SPH resolves the liquid flow and heat transport, including conjugate heat transfer at the walls; a lumped thermodynamic model based on mass and energy conservation describes the ullage.
Only the interface is assumed to be at saturation.
The bulk vapour temperature may therefore differ from the saturation temperature, so vapour-to-interface heat transfer is modelled explicitly.
An interfacial energy balance determines the phase-change rate without empirical accommodation coefficients.
A conductive Robin-type boundary condition imposes saturation at the interface without resetting the temperatures of particles brought to the surface by mixing.
The effective area of each surface particle is estimated from the local tangential particle density.
To maintain a fixed number of equal-mass liquid particles, the net mass change is distributed uniformly across the liquid, and a corrective volumetric heat source accounts for the resulting sensible-energy mismatch.
The framework is verified against experimental data, analytical solutions, and thermodynamic equilibrium states.
Finally, the framework is applied to a liquid-nitrogen tank experiment that includes self-pressurisation, active pressurisation and thermal relaxation.
The vapour-side heat-transfer coefficients given by natural-convection correlations are corrected by assimilating the measured pressure and the reconstructed mean vapour temperature.

The remainder of the article is organised as follows.
Section~\ref{sec2} introduces the coupled formulation.
Section~\ref{sec:verification_cases} describes the verification cases, and Section~\ref{sec:validation} presents the experiment and the data assimilation procedure.
Sections~\ref{sec:results} and~\ref{sec:validation_results} present the corresponding results, and Section~\ref{sec.conclusions} concludes the paper. 

\section{Numerical methodology}\label{sec2}

\begin{figure}[htbp]
\centering
\includegraphics[width=0.8\linewidth]{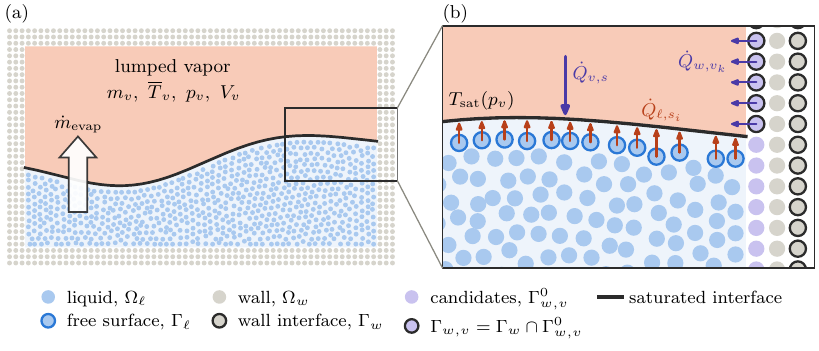}
\caption{Schematic of the hybrid SPH-ullage framework.
(a) The liquid and solid wall are discretised with SPH particles, while the vapour is represented by a lumped thermodynamic model.
Mass is exchanged at rate $\dot m_\mathrm{evap}$ across the saturated liquid--vapour interface.
(b) Close-up of the boxed region: rings mark the detected free-surface particles $\Gamma_\ell$ (blue) and wall interface particles $\Gamma_w$ (black).
Purple shading marks the fixed wall candidate set $\Gamma_{w,v}^{0}$.
Arrows indicate the positive direction of the heat rates from the liquid particles and the vapour toward the saturated interface, $\dot Q_{\ell,s_i}$ and $\dot Q_{v,s}$, and from the exposed wall particles toward the vapour, $\dot Q_{w,v_k}$.
Their sums over the corresponding interface sets, $\dot Q_{\ell,s}$ and $\dot Q_{w,v}$, are defined in Sections~\ref{sec:thermal_coupling} and \ref{sec:phase_change_modelling}.}
\label{fig:framework_schematic}
\end{figure}

The proposed framework, shown in \autoref{fig:framework_schematic}, couples a non-isothermal SPH solver for the liquid and solid walls with a lumped thermodynamic model of the ullage.
The SPH solver advances the mass, momentum, and energy balances for the liquid particles and solves the heat-conduction equation for the solid particles (Section~\ref{sec:sph_formulation}).
The ullage is modelled as a homogeneous control volume.
Its mass and energy balances, together with a thermodynamic closure, determine the pressure, bulk vapour temperature, and saturation temperature (Section~\ref{subsec:ullage_governing_equations}).

The models exchange heat at the wall--vapour boundary and heat and mass at the liquid--vapour interface.
Both interfaces are identified from the particle distribution.
Each interfacial particle is assigned an effective exchange area (Section~\ref{sec:interface_geometry}), which weights its contribution to heat transfer (Section~\ref{sec:thermal_coupling}).

The liquid--vapour interface is treated as an infinitesimally thin control volume at the saturation temperature set by the ullage pressure.
An interfacial energy balance determines the phase-change rate; the resulting mass change is distributed uniformly among the liquid particles (Section~\ref{sec:phase_change_modelling}).
Section~\ref{sec:time_integration} describes the time integration of the coupled equations.

\subsection{Non-isothermal SPH formulation with conjugate heat transfer}
\label{sec:sph_formulation}

The liquid flow is modelled using the weakly compressible $\delta$-SPH formulation \citep{marrone_2011,DOMINGUEZ2022867}, in which the incompressibility constraint is replaced by a stiff equation of state that relates pressure to density.
The numerical speed of sound $c_0$ is chosen such that $\mathrm{Ma}=U/c_0\ll 1$, where $U$ is a characteristic liquid velocity.
Kinematic viscosity is constant, and thermal expansion enters only through the Boussinesq buoyancy term.
Pressure work and viscous heating are neglected.

The Lagrangian balances of mass, momentum and thermal energy in the bulk liquid read
\begin{align}
\frac{D\rho}{Dt} &= -\rho \nabla \cdot \mathbf{u}, \label{eq:ns_continuity}\\
\frac{D\mathbf{u}}{Dt} &= -\frac{\nabla p}{\rho} + \nu \nabla^2 \mathbf{u} + \mathbf{a}_\mathrm{ext} - \mathbf{g}\beta(T-T_\mathrm{ref}), \label{eq:ns_momentum}\\
\rho c_p \frac{DT}{Dt} &= \nabla \cdot (\kappa \nabla T) + \dot{q}_{\mathrm{vol}}, \label{eq:ns_energy}
\end{align}
where $D/Dt$ is the material derivative; $\rho$, $\mathbf{u}$, $p$, and $T$ denote density, velocity, pressure, and temperature.
The material properties $\nu$, $\beta$, $c_p$, and $\kappa$ are the kinematic viscosity, thermal expansion coefficient, specific heat capacity, and thermal conductivity, respectively.
The imposed body acceleration $\mathbf{a}_\mathrm{ext}$ includes gravity, $\mathbf{g}$, whose magnitude is $g$.
The Boussinesq term is evaluated relative to the reference temperature $T_\mathrm{ref}$, and $\dot{q}_{\mathrm{vol}}$ denotes the volumetric heat source.

The liquid and solid domains are discretised into particles with initially uniform volumes and equal masses within each material.
Each particle $i$ has position $\mathbf{r}_i$, mass $m_i$, density $\rho_i$, velocity $\mathbf{u}_i$, and temperature $T_i$.
Spatial derivatives are approximated by weighted sums over neighbouring particles $j$ using the Wendland $C^2$ kernel \citep{Wendland1995,DOMINGUEZ2022867}, with smoothing length $h$ and support radius $2h$.
We use a smoothing length $h=2\Delta x_\mathrm{ini}$ in 2D and $h=\sqrt{3}\Delta x_\mathrm{ini}$ in 3D, where $\Delta x_\mathrm{ini}$ is the initial particle spacing.
We define the relative position as $\mathbf{r}_{ij}=\mathbf{r}_i-\mathbf{r}_j$, the kernel as $W_{ij}=W(|\mathbf{r}_{ij}|,h)$, and its gradient with respect to $\mathbf{r}_i$ as $\nabla_i W_{ij}$.

The discrete continuity equation includes two additional terms: (1) the density-diffusion term $\mathcal{D}_i$ of \citet{FOURTAKAS2019346}, which filters short-wavelength variations in the density field and (2) the volumetric mass source $\dot{m}_{\mathrm{vol},i}$, which accounts for particle-mass changes due to phase change (Section~\ref{sec:particle_phase_change}).
The discrete balances for liquid particle $i$ are
\begin{align}
\label{eq:sph_continuity}
\frac{d\rho_i}{dt} &= -\rho_i \sum_j \frac{m_j}{\rho_j} (\mathbf{u}_j-\mathbf{u}_i)\cdot\nabla_i W_{ij} + \mathcal{D}_i + \dot{m}_{\mathrm{vol},i},\\
\label{eq:sph_momentum}
\frac{d\mathbf{u}_i}{dt} &= \sum_j \left[ -m_j\frac{p_i+p_j}{\rho_i\rho_j}\nabla_i W_{ij} + \mathbf{\Pi}_{ij} \right] + \mathbf{a}_\mathrm{ext} - \mathbf{g}\beta(T_i-T_\mathrm{ref}),\\
\label{eq:sph_energy}
\frac{dT_i}{dt} &= \frac{1}{\rho_i c_{p,i}}\left[ \sum_j \frac{4\kappa_i\kappa_j}{\kappa_i+\kappa_j} \frac{m_j}{\rho_j} \frac{\mathbf{r}_{ij}\cdot\nabla_i W_{ij}}{|\mathbf{r}_{ij}|^2} (T_i-T_j) + \dot{q}_{\mathrm{vol},i} \right],
\end{align}
where $d/dt$ denotes the time derivative following particle $i$.

The viscous acceleration, $\nu\nabla^2\mathbf{u}$, is discretised as $\sum_j\mathbf{\Pi}_{ij}$ using the laminar formulation of \citet{lo_simulation_2002}:
\begin{equation}
\mathbf{\Pi}_{ij} = m_j\frac{4\nu\mathbf{r}_{ij}\cdot\nabla_i W_{ij}}{(\rho_i+\rho_j)(|\mathbf{r}_{ij}|^2+0.01h^2)} (\mathbf{u}_i-\mathbf{u}_j),
\end{equation}
where $0.01h^2$ regularises the denominator.

The pressure of each liquid particle is obtained from the Tait equation of state,
\begin{equation}
p_i = \frac{\rho_0c_0^2}{\gamma} \left[\left(\frac{\rho_i}{\rho_0}\right)^\gamma - 1 + \chi\right],
\end{equation}
where $\rho_0$ is the reference density, $\gamma$ is the polytropic exponent (typically 7 for liquids), and $\chi$ is a dimensionless background-pressure parameter.
The numerical speed of sound is selected to satisfy $c_0\geq 10U_{\max}$, where $U_{\max}$ is the maximum liquid speed.
For quiescent cases, we use $c_0\geq 10\sqrt{gH_\ell}$, where $H_\ell$ is the liquid depth.
These criteria limit relative density variations to about 1\% while permitting larger time steps than the physical speed of sound would allow \citep{DOMINGUEZ2022867}.
The parameter $\chi$ is used only for internal flows, where it prevents artificial negative pressures \citep{Morris_1996_background-pressure}.

Wall particles remain fixed.
Their hydrodynamic properties are reconstructed from neighbouring liquid particles using the modified Dynamic Boundary Conditions (mDBC) of \citet{english_modified_2022} to enforce wall impermeability.
Only the energy equation~\eqref{eq:sph_energy} is advanced for the wall particles, using the corresponding solid material properties.
The conductive sum includes liquid--solid particle pairs, thereby accounting for conjugate heat transfer.
Perfect thermal contact is assumed, so that temperature and normal heat flux are continuous across the liquid--solid interface.
The factor $4\kappa_i\kappa_j/(\kappa_i+\kappa_j)$---twice the harmonic mean of the conductivities---accounts for the conductivity jump across the interface \citep{cleary_monaghan_conduction}.
For isothermal walls, particle temperatures are prescribed.

\subsection{Lumped ullage balances and thermodynamic closure}
\label{subsec:ullage_governing_equations}

The ullage is modelled as a homogeneous control volume containing a single-species vapour.
This lumped approximation neglects spatial variations in thermodynamic properties, including the temperature and density gradients associated with buoyancy-driven stratification.
The vapour state is governed by mass and energy balances, together with an equation of state and a saturation relation.

The total vapour mass, $m_v$, changes at the net evaporation rate across the liquid--vapour interface:
\begin{equation}
    \frac{\mathrm d m_v}{\mathrm dt} = \dot{m}_{\mathrm{evap}}.
\end{equation}
The bulk vapour density is $\rho_v=m_v/V_v$, where the ullage volume $V_v$ is obtained from the internal tank volume $V_{\mathrm{tot}}$ and the instantaneous liquid volume $V_\ell$ as
\begin{equation}
    V_v=V_{\mathrm{tot}}-V_\ell, \qquad V_\ell=\sum_{i\in\Omega_\ell}\frac{m_i}{\rho_i},
\end{equation}
with $\Omega_\ell$ denoting the set of liquid particles.

The vapour energy balance is
\begin{equation}
    \frac{\mathrm d}{\mathrm dt} \left[m_v u_v(\rho_v,\overline{T}_v)\right] = \dot Q_{w,v}-\dot Q_{v,s} +\mathcal{h}^{\mathrm{sat}}_v\dot m_{\mathrm{evap}}{}-p_v\frac{\mathrm d V_v}{\mathrm dt},
    \label{eq:gas_balance}
\end{equation}
where $u_v$ is the specific internal energy, $\overline{T}_v$ the bulk temperature, and $\mathcal{h}^{\mathrm{sat}}_v$ the specific enthalpy of saturated vapour.
The heat-transfer rates $\dot Q_{w,v}$ and $\dot Q_{v,s}$ are, respectively, from the walls to the vapour and from the vapour to the saturated interface.
The last term is the pressure work associated with changes in ullage volume, where $p_v$ is the ullage pressure.

Because thermal expansion is omitted from the liquid continuity equation, the ullage volume changes only through phase change, apart from small fluctuations due to weak compressibility.
The pressure work is therefore evaluated with $\mathrm dV_v/\mathrm dt\simeq\dot m_{\mathrm{evap}}/\rho_\ell$, where $\rho_\ell$ is the liquid density.

The mass and energy balances are closed using either an ideal-gas or a real-fluid description of the vapour, depending on the test case.

The \emph{ideal-gas closure} assumes constant specific heats and saturated-vapour enthalpy.
It relates the saturation temperature to the ullage pressure using the integrated Clausius--Clapeyron relation.
The resulting thermodynamic relations are
\begin{equation}
\left\{
\begin{aligned}
    p_v &= \rho_v R_v\overline{T}_v,\\
    u_v &= c_{v,v}\overline{T}_v+u_{\mathrm{ref}},\\
    \mathcal{h}^{\mathrm{sat}}_v &= \mathcal{h}^{\mathrm{sat}}_{v,\mathrm{ref}},\\
    T_{\mathrm{sat}} &= \left[ \frac{1}{T_{\mathrm{sat,ref}}} -\frac{R_v}{\mathcal L_v} \ln\left(\frac{p_v}{p_{\mathrm{ref}}}\right) \right]^{-1},
\end{aligned}
\right.
\label{eq:ideal_gas_ullage_closure}
\end{equation}
where $R_v$ is the specific gas constant, $c_{v,v}$ the specific heat capacity at constant volume, $u_{\mathrm{ref}}$ an energy-reference offset, and $\mathcal{h}^{\mathrm{sat}}_{v,\mathrm{ref}}$ the prescribed saturated-vapour enthalpy.
The integrated Clausius--Clapeyron relation assumes constant latent heat, $\mathcal L_v$, and a liquid specific volume negligible relative to that of the vapour.
The pair $(p_{\mathrm{ref}},T_{\mathrm{sat,ref}})$ specifies the reference saturation state.
These assumptions allow analytical reference solutions for verification, including the wall--ullage relaxation case (Section~\ref{sec:wall_ullage_verification}).

The \emph{real-fluid closure} accounts for non-ideal vapour behaviour and state-dependent properties using the Helmholtz-energy equation of state implemented in CoolProp \citep{bell_2014}.
The pressure, $p_v$, and bulk vapour temperature, $\overline{T}_v$, are evaluated from the bulk state $(\rho_v,u_v)$.
The saturation temperature, $T_{\mathrm{sat}}$, and saturated-vapour enthalpy, $\mathcal{h}^{\mathrm{sat}}_v$, are evaluated at the ullage pressure.
This closure is used for the closed-system relaxation case (Section~\ref{sec:closed_system_equilibration}) and the experimental case (Section~\ref{sec:validation}).

\subsection{Interface identification and exchange area estimation}
\label{sec:interface_geometry}

The heat-transfer rates $\dot Q_{w,v}$ and $\dot Q_{v,s}$ in the ullage energy balance~\eqref{eq:gas_balance} require closure because the vapour flow and temperature fields are not spatially resolved.
Their evaluation requires estimates of the exchange areas, developed in this section, and models for the corresponding heat fluxes (Section~\ref{sec:thermal_coupling}).
Estimating the exchange areas involves identifying particles exposed to the ullage (Section~\ref{sec:interface_detection}) and determining the portion of the interface represented by each particle (Section~\ref{sec:interface_area_estimation}).

\subsubsection{Interface particle identification}
\label{sec:interface_detection}

Following standard SPH practice \citep{marrone_2010,zheng_2021}, interface particles are identified by the asymmetry of their kernel support.
This asymmetry is quantified by the kernel-support deficiency vector:
\begin{equation}
    \boldsymbol{\xi}_i = \sum_j \frac{m_j}{\rho_j} \nabla_i W_{ij}.
\end{equation}
In the bulk, the approximately isotropic distribution of neighbouring particles gives $\|\boldsymbol{\xi}_i\|\approx 0$.
Near a free surface, missing neighbours on the vapour side break this symmetry, producing a non-zero vector directed into the liquid.

The set of interface particles is defined as
\begin{equation}
    \Gamma = \left\{i:\hat{\xi}_i>\hat{\xi}_\mathrm{lim}\right\}, \qquad \hat{\xi}_i=h\|\boldsymbol{\xi}_i\|,
\end{equation}
where $\hat{\xi}_\mathrm{lim}$ is a dimensionless threshold chosen to identify a single layer of interface particles.
The liquid and wall particles in $\Gamma$ define the free-surface and solid-surface sets $\Gamma_\ell$ and $\Gamma_w$, respectively.

The kernel-support criterion also identifies particles on the outer wall faces, so a geometrical selection is needed to isolate those exposed to the ullage.
A fixed candidate set, $\Gamma_{w,v}^{0}$, is defined at initialisation, as illustrated in \autoref{fig:framework_schematic}(b).
The exposed-wall set is then updated at each time step as
\begin{equation}
    \Gamma_{w,v}=\Gamma_w\cap\Gamma_{w,v}^{0}.
\end{equation}

\subsubsection{Exchange area estimation}
\label{sec:interface_area_estimation}

Each particle $k$ in $\Gamma_\ell$ or $\Gamma_{w,v}$ is assigned an effective area, $A_k^{\mathrm{eff}}$, representing its contribution to the total exchange area.
The liquid--vapour and wall--vapour exchange areas are therefore
\begin{equation}
    A_{\Gamma_\ell} = \sum_{k\in\Gamma_\ell} A_k^{\mathrm{eff}}, \qquad A_{\Gamma_{w,v}} = \sum_{k\in\Gamma_{w,v}} A_k^{\mathrm{eff}}.
\end{equation}
Without explicit interface reconstruction, the effective areas must be estimated from the particle distribution.

The solid-wall particle arrangement remains fixed throughout the simulation.
Each exposed wall particle is therefore assigned the constant effective area $A_k^{\mathrm{eff}}=(\Delta x_\mathrm{ini})^{D-1}$, where $D$ is the spatial dimension.

Area estimation is more challenging at the liquid free surface.
Asymmetric interactions near the interface can cause particle clustering \citep{WANG2019_pshifting,JANDAGHIAN2022_pshifting}, increasing the number of surface particles without increasing the physical surface area.
Since the individual particle volumes remain nearly unchanged, an estimate based on particle volume alone may overestimate the exchange area and, consequently, the associated heat- and mass-transfer rates.
An effective-area estimator must therefore account for variations in local surface-particle density.

Three estimators are considered for the liquid free surface.
The first uses particle volume; the second uses kernel-support deficiency.
The third, introduced here, estimates effective area directly from local tangential particle density.

\begin{enumerate}

\item \textit{Volume-based weighting.}
The simplest estimate follows from the characteristic length associated with the particle volume,
\begin{equation}
    A^\mathrm{eff}_{k} = \left(\frac{m_k}{\rho_k}\right)^{(D-1)/D}.
    \label{eq:volume_weighted_area}
\end{equation}
For uniformly seeded particles at their initial volume, this reduces to $(\Delta x_\mathrm{ini})^{D-1}$.
This estimate does not depend on the local surface-particle density and serves as a baseline.

\item \textit{Kernel-support deficiency weighting (KSD).}
This estimator exploits the sensitivity of the kernel-support deficiency to the local particle distribution, following approaches used in SPH surface-tension modelling \citep{hirschler_2017,bierwisch_2021}.
The effective area is obtained by weighting the particle volume by the magnitude of the kernel-support deficiency vector,
\begin{equation}
    A^\mathrm{eff}_k = C_w \|\boldsymbol{\xi}_k\| \frac{m_k}{\rho_k},
    \label{eq:kernel_weighted_area}
\end{equation}
where $C_w$ is a dimensionless normalisation coefficient calibrated for a Cartesian particle distribution with a planar free surface (Appendix~\ref{app:area_calibration}).
It depends on the smoothing kernel, spatial dimension, and ratio $h/\Delta x_\mathrm{ini}$.
For a given particle volume, a smaller kernel-support deficiency yields a smaller effective area.
Since $\boldsymbol{\xi}_k$ is already computed for interface identification, this estimator adds negligible computational cost.

\item \textit{Local tangential particle density weighting (TPD).}
The proposed estimator builds on inverse particle-number-density weighting, previously used to estimate particle volumes \citep{akinci_2012} and surface areas \citep{schulze_sbalzarini_2026} in non-uniform distributions.
It estimates the local number of particles per unit surface area and assigns the reciprocal to each particle.

For each free-surface particle $k$, the local surface-particle density is estimated from its tangential distances, $d_{t,kj}$, to neighbouring free-surface particles $j\in\mathcal N_k$.
The estimate uses a surface kernel $W_{D-1}$ normalised in $D-1$ spatial dimensions:
\begin{equation}
    n_{s,k}=W_{D-1}(0,h_s) + \sum_{j\in\mathcal N_k} W_{D-1}(d_{t,kj},h_s),
    \label{eq:tcd_density}
\end{equation}
where $h_s\leq h$ is the surface-kernel smoothing length.
The first term accounts for particle $k$ itself, which is excluded from $\mathcal N_k$.
The effective area is
\begin{equation}
    A_k^\mathrm{eff}=\frac{1}{n_{s,k}}.
    \label{eq:tcd_area}
\end{equation}
A higher local surface-particle density reduces the area assigned to each particle, compensating for clustering.
The estimator assumes a single, locally planar layer of surface particles within the support of $W_{D-1}$.
Appendix~\ref{app:tcd} details the construction of $\mathcal N_k$ and the calculation of tangential distances.

\end{enumerate}

\subsection{Interfacial heat transfer}
\label{sec:thermal_coupling}

Interfacial heat-transfer rates are calculated by integrating local heat fluxes over the exchange areas defined in Section~\ref{sec:interface_geometry}.
Vapour-side fluxes are modelled using convective heat-transfer coefficients (Section~\ref{sec:ullage_coupling}); the liquid-side flux is calculated from conduction between the free-surface particles and the saturated interface (Section~\ref{sec:liquid_thermal_freesurface_bc}).
Equivalent volumetric heat sources impose the corresponding thermal boundary conditions on the wall and free-surface particles in Eq.~\eqref{eq:sph_energy}.

\subsubsection{Convective heat exchange with the vapour}
\label{sec:ullage_coupling}

Convective heat transfer from the walls to the vapour and from the vapour to the saturated liquid--vapour interface is modelled using the coefficients $h_{w,v}$ and $h_{v,s}$, respectively.
The resulting heat-transfer rates are
\begin{equation}
    \begin{cases}
        \dot Q_{w,v}=\displaystyle\sum_{k\in\Gamma_{w,v}} A_k^{\mathrm{eff}}h_{w,v} \left(T_k-\overline{T}_v\right),\\[6pt]
        \dot Q_{v,s}=A_{\Gamma_\ell}h_{v,s} \left(\overline{T}_v-T_\mathrm{sat}\right).
    \end{cases}
\end{equation}
The heat-transfer coefficients are held constant in the verification cases.
For the experimental case in Section~\ref{sec:validation}, they are evaluated at each time step using heat-transfer correlations.
These correlation-based estimates provide prior information for the data-assimilation procedure described in Section~\ref{sec:vapor_closure}.

Wall--vapour heat exchange enters the SPH energy equation as an equivalent volumetric heat source applied to each exposed wall particle:
\begin{equation}
    \dot q_{\mathrm{vol},\Gamma_{w,v},k}= \frac{\rho_k A_k^{\mathrm{eff}}h_{w,v}}{m_k} \left(\overline{T}_v-T_k\right), \qquad k\in\Gamma_{w,v}.
    \label{eq:wall_vapor_volumetric_source}
\end{equation}

\subsubsection{Thermal coupling at the liquid free surface}
\label{sec:liquid_thermal_freesurface_bc}

Local thermodynamic equilibrium imposes the Dirichlet condition $T=T_\mathrm{sat}$ at the liquid--vapour interface.
In SPH, this condition can be enforced either by imposing the corresponding heat flux through an equivalent volumetric source \citep{bierwisch_2021,meier_2021}, or by setting the free-surface particle temperatures directly, $T_k=T_\mathrm{sat}$ for $k\in\Gamma_\ell$ \citep{calderon_sanchez_sloshing}.

However, the latter approach is problematic in flows involving large free-surface deformations and strong mixing, because particles may enter and leave $\Gamma_\ell$ repeatedly and setting $T_k=T_\mathrm{sat}$ whenever a particle enters $\Gamma_\ell$ introduces an instantaneous change in its sensible energy, $m_kc_p(T_\mathrm{sat}-T_k)$, which is not accounted for by the interfacial heat flux.

The proposed treatment distinguishes between the temperature of the physical interface, held at saturation, and that of the free-surface particles.
Each particle $k\in\Gamma_\ell$ is assumed to lie a characteristic distance $\Delta x_k/2$ from the interface, where $\Delta x_k=(m_k/\rho_k)^{1/D}$.
A one-sided approximation to the normal temperature gradient then gives the conductive heat flux from the interface to the particle:
\begin{equation}
    q''_{\Gamma_\ell\rightarrow k}= 2\kappa_k\frac{T_\mathrm{sat}-T_k}{\Delta x_k}.
    \label{eq:liquid_interface_heat_flux}
\end{equation}

As in a finite-volume boundary treatment, the Dirichlet condition at the physical interface is applied through a conductive thermal resistance, $\Delta x_k/(2\kappa_k)$.
At the particle level, Eq.~\eqref{eq:liquid_interface_heat_flux} is therefore equivalent to a Robin condition with heat-transfer coefficient $2\kappa_k/\Delta x_k$.
This approach is referred to below as the Robin-type boundary condition.

The gradient approximation is exact for a linear temperature profile when the particle is located at the assumed distance, $\Delta x_k/2$, from the interface.
For finite heat flux, $T_k$ approaches $T_\mathrm{sat}$ as $\Delta x_k$ tends to zero.

The corresponding volumetric heat source in the SPH energy equation~\eqref{eq:sph_energy} reads
\begin{equation}
    \dot{q}_{\mathrm{vol},\Gamma_\ell,k} = \frac{\rho_k A^{\mathrm{eff}}_k}{m_k} q''_{\Gamma_\ell\rightarrow k} = \frac{2\rho_k A^{\mathrm{eff}}_k\kappa_k}{m_k\Delta x_k} \left(T_\mathrm{sat}-T_k\right), \qquad k\in\Gamma_\ell.
    \label{eq:liquid_interface_volumetric_source}
\end{equation}

\subsection{Phase-change modelling}
\label{sec:phase_change_modelling}

The net phase-change rate is obtained from an energy balance at the saturated liquid--vapour interface (Section~\ref{subsec:phase_change}).
To preserve equal particle masses and a fixed number of particles, the resulting mass variation is distributed uniformly over the liquid domain (Section~\ref{sec:particle_phase_change}).

\subsubsection{Phase-change closure}
\label{subsec:phase_change}

The net evaporation rate, $\dot{m}_{\mathrm{evap}}$, is determined by the energy balance at the saturated liquid--vapour interface:
\begin{equation}
    \dot{m}_{\mathrm{evap}} = \frac{\dot Q_{v,s}+\dot Q_{\ell,s}}{\mathcal{L}_v},
    \label{eq:phase_change_rate}
\end{equation}
where $\mathcal{L}_v$ is the latent heat of vaporisation, and both heat-transfer rates are defined as positive towards the interface.
The liquid-side contribution is obtained by integrating the conductive heat flux from Eq.~\eqref{eq:liquid_interface_heat_flux} over the free surface:
\begin{equation}
    \dot Q_{\ell,s} = -\sum_{k\in\Gamma_\ell} A^\mathrm{eff}_k q''_{\Gamma_\ell\rightarrow k}.
\end{equation}
Thus, $\dot{m}_{\mathrm{evap}}>0$ denotes evaporation, whereas $\dot{m}_{\mathrm{evap}}<0$ denotes condensation.

Assuming local saturation, $T_\mathrm{sat}=T_\mathrm{sat}(p_v)$, neglects the kinetic resistance to phase change.
The approximation is justified when this resistance, estimated from the linearised Schrage relation \citep{carey_2008}, is small relative to the conductive resistance imposed by the free-surface thermal boundary condition (Section~\ref{sec:liquid_thermal_freesurface_bc}).
Their ratio is
\begin{equation}
    \frac{R_\mathrm{kin}}{R_\mathrm{cond}} = \frac{1/h_\mathrm{kin}}{\Delta x_k/(2\kappa_\ell)} = \frac{2\kappa_\ell}{h_\mathrm{kin}\Delta x_k},
\end{equation}
where $h_\mathrm{kin}$ denotes the kinetic heat-transfer coefficient.

For nitrogen at 184~kPa---the maximum ullage pressure in the experimental case (Section~\ref{sec:validation})---the linearised Schrage relation gives $h_\mathrm{kin}\approx 8.6\times10^{6}[2\sigma/(2-\sigma)]~\mathrm{W\,m^{-2}\,K^{-1}}$, where $\sigma$ is the accommodation coefficient.
At the finest resolution used in that case, $\Delta x_k\approx\Delta x_\mathrm{ini}=1.41$~mm, giving an equivalent conductive heat-transfer coefficient of $2\kappa_\ell/\Delta x_\mathrm{ini}\approx199~\mathrm{W\,m^{-2}\,K^{-1}}$.
Accordingly, the kinetic resistance is less than 1\% of the conductive resistance when $\sigma>3\times10^{-3}$.

\subsubsection{Particle phase-change treatment}
\label{sec:particle_phase_change}

Equation~\eqref{eq:phase_change_rate} gives the net evaporation rate and thus the rate of change of the total liquid mass.
The proposed treatment distributes this mass change uniformly among the liquid particles and applies a corrective heat source to maintain consistency with the interfacial energy balance.

To maintain a fixed number of equal-mass particles, each liquid particle's mass evolves according to
\begin{equation}
    \frac{\mathrm d m_i}{\mathrm dt} = -\frac{\dot m_{\mathrm{evap}}}{n_\ell}, \qquad i\in\Omega_\ell,
    \label{eq:uniform_mass}
\end{equation}
where $n_\ell$ is the total number of liquid particles.
This avoids the mass heterogeneity that can arise when updates are restricted to free-surface particles \citep{yang_kong_2017,calderon_sanchez_sloshing,DAS2015}, and the associated need for particle splitting, merging, or variable smoothing lengths.

Because the particles undergoing the mass update are not all at the saturation temperature, the redistribution creates a discrepancy in the sensible-energy balance.
For constant liquid specific heat capacity $c_{p,\ell}$, the sensible-energy rate associated with mass transfer at the interface is
\begin{equation}
    \dot{E}_{\mathrm{sat}} = -\dot{m}_{\mathrm{evap}}c_{p,\ell}T_\mathrm{sat},
    \label{eq:E_sat}
\end{equation}
whereas the distributed mass update yields
\begin{equation}
    \dot{E}_{\mathrm{uniform}} = c_{p,\ell}\sum_{i\in\Omega_\ell} \frac{\mathrm d m_i}{\mathrm dt}T_i.
    \label{eq:E_uniform}
\end{equation}
The difference is corrected by a volumetric heat source in Eq.~\eqref{eq:sph_energy}:
\begin{equation}
    \dot{q}_{\mathrm{vol},pc,i} = \frac{\rho_i}{M_\ell} \left(\dot{E}_{\mathrm{sat}}-\dot{E}_{\mathrm{uniform}}\right),
    \label{eq:pc_heat_source}
\end{equation}
where $M_\ell=\sum_{i\in\Omega_\ell}m_i$ is the total liquid mass.
With this correction, the sensible-energy change of the mass updates equals that of mass transfer at the saturation temperature.

Following \citet{yang_kong_2017}, the prescribed particle mass change also enters the SPH continuity equation~\eqref{eq:sph_continuity} through a volumetric mass source,
\begin{equation}
    \dot m_{\mathrm{vol},i} = \frac{\rho_i}{m_i}\frac{\mathrm d m_i}{\mathrm dt}, \qquad i\in\Omega_\ell.
    \label{eq:phase_change_density_source_term}
\end{equation}

Acting alone, this source gives $\mathrm d(m_i/\rho_i)/\mathrm dt=0$, so particle volume remains constant during the mass update.
The resulting density change induces a pressure perturbation through the Tait equation of state.
Because kernel support is incomplete at the free surface, this perturbation creates an unbalanced pressure force on surface particles, driving contraction or expansion of the liquid domain.

Thus, local interface recession or advancement is represented by contraction or expansion of the entire liquid domain.
The treatment is applicable under two conditions, relating to the phase-change rate and cumulative mass transfer.

The first condition concerns heat transport near the interface.
For evaporation from a quiescent liquid, the physical interface recedes relative to the liquid at a velocity of magnitude $|\dot m''|/\rho_\ell$, where $\dot m''$ is the local evaporative mass flux.
In the distributed formulation, free-surface particles move with the interface.
The resulting difference in advective heat transport is negligible relative to thermal diffusion when the phase-change P\'eclet number is small:
\begin{equation}
    \mathrm{Pe}_{\mathrm{pc}} = \frac{|\dot m''|\delta_T}{\rho_\ell\alpha_\ell} \ll 1,
    \label{eq:phase_change_peclet}
\end{equation}
where $\delta_T$ is the thermal boundary-layer thickness and $\alpha_\ell$ is the liquid thermal diffusivity.
If liquid-side conduction dominates the interfacial energy balance, $|\dot m''|\mathcal L_v\simeq \kappa_\ell|\Delta T|/\delta_T$, where $\Delta T$ is the temperature difference across the boundary layer.
The condition then reduces to
\begin{equation}
    \mathrm{Pe}_{\mathrm{pc}} \simeq \mathrm{Ste} = \frac{c_{p,\ell}|\Delta T|}{\mathcal L_v} \ll 1.
    \label{eq:phase_change_stefan}
\end{equation}

The second condition limits cumulative mass transfer.
Contraction or expansion of the liquid domain changes the spatial distribution of thermal stratification; this effect remains small when the transferred mass is a small fraction of the total liquid mass.
The same restriction limits changes in particle spacing relative to the smoothing length, preserving the calibrations of $\hat{\xi}_\mathrm{lim}$, $C_w$, and $d_{n,\max}$, which are based on the initial ratio $h/\Delta x_\mathrm{ini}$ (Appendices~\ref{app:area_calibration} and~\ref{app:tcd}).

Both conditions are met during the gradual self-pressurisation and thermal relaxation of closed cryogenic tanks considered in this work.
In the experimental case of Section~\ref{sec:validation}, the Stefan number, evaluated using $\Delta T=T_\mathrm{sat}-T_{\ell,\mathrm{deep}}$, remains below approximately 0.04.
By contrast, the evaporating-film benchmark (Section~\ref{sec:nusselt_film}) removes a substantial fraction of the initial liquid mass and deliberately violates the second condition to test the limits of the distributed treatment (Section~\ref{sec:nusselt_evaporating}). 

\subsection{Time integration}
\label{sec:time_integration}

The coupled SPH and lumped-ullage equations are integrated using a second-order predictor--corrector scheme \citep{DOMINGUEZ2022867}.
Heat- and mass-transfer rates are recalculated at the predicted half-step from the updated liquid, vapour, and wall states.

The time step is constrained by acoustic, viscous, and thermal-diffusion stability limits, as well as by the relative change in liquid mass:
\begin{equation}
    \Delta t \leq \min\left(
    C_\mathrm{CFL}\frac{h}{c_0+U_{\max}},\;
    C_\nu\frac{h^2}{\nu},\;
    C_\alpha\min_i\frac{\rho_i c_{p,i}h^2}{\kappa_i},\;
    C_\mathrm{pc}\frac{M_\ell}{|\dot m_\mathrm{evap}|}
    \right).
    \label{eq:time_step}
\end{equation}
The constants are $C_\mathrm{CFL}=0.25$, $C_\nu=0.125$, $C_\alpha=0.1$, and $C_\mathrm{pc}=0.1$.
The thermal-diffusion limit is evaluated for both liquid and solid particles.
The final limit constrains the fraction of liquid mass transferred per time step and thus the density perturbation caused by the volumetric mass source in Eq.~\eqref{eq:phase_change_density_source_term}.

At each predictor--corrector stage, the same phase-change rate, $\dot m_\mathrm{evap}$, updates the liquid and vapour masses.
In the absence of external mass fluxes, this ensures total-mass conservation to within round-off error.

\section{Verification test cases}\label{sec:verification_cases}

Five verification benchmarks are considered.
The first three focus on the SPH formulation: an isothermal sloshing case tests the effects of particle clustering on interface detection and the three free-surface area estimators; a vertical-channel case verifies coupling between the energy and momentum equations through Boussinesq buoyancy; and a falling-film case assesses the Robin-type thermal boundary condition at steady state and the distributed phase-change treatment during evaporation.

The final two benchmarks assess coupling to the lumped ullage model.
A vapour-filled cavity at constant vapour mass tests transient wall--vapour heat exchange.
A partially filled tank tests mass and energy conservation during phase change and the predicted equilibrium temperature and pressure.

All five benchmarks are two-dimensional and use a smoothing length of $h=2\Delta x_\mathrm{ini}$.
The weakly compressible SPH formulation uses a polytropic exponent of $\gamma=7$ and a density-diffusion coefficient of 0.1.
Spatial and temporal discretisation parameters, along with simulation durations, are reported in Table~\ref{tab:verification_sph_rev}.
Masses and energies are given per unit depth normal to the computational plane.

\begin{table}[htbp]
\centering
\caption{Numerical settings of the verification cases.
The resolution is given as the number of initial particle spacings $\Delta x_\mathrm{ini}$ across the indicated length; where several resolutions are used, the reference resolution is in bold.
$c_0$ is the numerical speed of sound and $\delta_w$ is the wall thickness.
}
\label{tab:verification_sph_rev}
\footnotesize
\setlength{\tabcolsep}{1.5pt}
\renewcommand{\arraystretch}{1.22}
\begin{tabular*}{\linewidth}{@{\extracolsep{\fill}}lcccc@{}}
\toprule
Case & Resolution & $c_0$ [m\,s$^{-1}$] & $\delta_w/\Delta x_\mathrm{ini}$ & End of run \\
\midrule
Sloshing &
$H/\Delta x_\mathrm{ini}=120,\ \bm{240}$ &
24.3 ($10\sqrt{gH}$) & 4 & $\omega_1 t=100$ \\
Channel &
$\delta/\Delta x_\mathrm{ini}=10,\ 20,\ 40,\ \bm{80}$ &
10 ($135\,U_{\max}$) & 4 & $t\nu/\delta^2=2.5$ \\
Falling film &
$\delta_0/\Delta x_\mathrm{ini}=10,\ 14,\ 20,\ 28,\ 40,\ 56,\ \bm{80}$ &
10 ($470\,U_{\max}$) & 4 &
$t\nu/\delta_0^2=5$, then $m_\ell/m_\ell(0)=0.2$ \\
Wall--ullage &
$L/\Delta x_\mathrm{ini}=500$ & -- & 5 & $t/\tau=26.3$ \\
Closed tank &
$H_\ell/\Delta x_\mathrm{ini}=50$ &
10 ($10.1\sqrt{gH_\ell}$) & 3 &
$t=60~\mathrm{s}$ \\
\bottomrule
\end{tabular*}
\end{table}

\subsection{Isothermal sloshing in a rectangular tank}
\label{sec:area_verification}

The isothermal sloshing benchmark is taken from \citet{frandsen_peng_2005}.
The rectangular tank is $W=1~\mathrm{m}$ wide and contains initially quiescent water to a depth of $H=0.6~\mathrm{m}$.
The prescribed horizontal displacement of the tank is
\begin{equation*}
x_{\mathrm{tank}}(t)=X_0\cos(\omega t), \qquad \omega=\hat\omega\omega_1,\qquad \omega_1=\sqrt{\frac{\pi g}{W}\tanh\!\left(\frac{\pi H}{W}\right)},
\end{equation*}
where $\omega_1$ is the first natural sloshing frequency.
The subresonant forcing ($X_0/W=0.006$, $\hat\omega=0.85$) produces a beating response.
The tank is first held at rest for $2~\mathrm{s}$, allowing the particles to reorganise from their initial lattice arrangement, before the acceleration is applied; time $t$ is measured from the onset of forcing.
The equations are solved in the tank frame, with horizontal body acceleration $-\ddot x_{\mathrm{tank}}=X_0\omega^2\cos(\omega t)$ and kinematic viscosity $\nu=10^{-6}~\mathrm{m^2\,s^{-1}}$.
The predicted free-surface elevation, measured $0.20~\mathrm{m}$ from the left tank wall, is compared with experimental data over approximately 16 natural sloshing periods.

This test case is used to assess the effect of the threshold $\hat\xi_{\mathrm{lim}}$ on interface detection, and to compare the free-surface length given by the three area estimators with that of a cosine-series fit to the uppermost liquid particles.
The tangential particle density (TPD) estimator uses $h_s=h$, $d_{n,\max}=\Delta x_\mathrm{ini}$, and $\theta_{\max}=60^\circ$ (Appendix~\ref{app:tcd}).

\subsection{Natural convection in a vertical channel}
\label{sec:channel_verification}

\begin{figure}[htbp]
\centering
\includegraphics[width=0.7\linewidth]{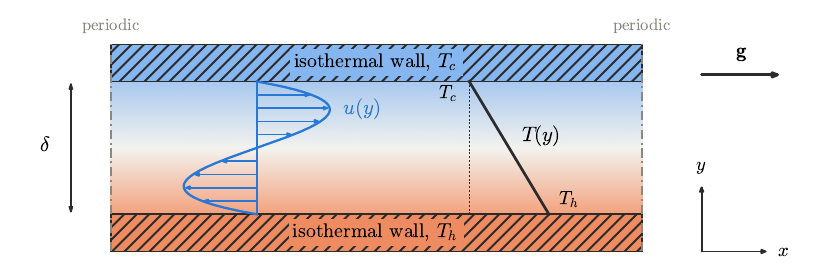}
\caption{Schematic of the vertical channel with isothermal walls and streamwise periodicity.}
\label{fig:buo_schematic}
\end{figure}

The benchmark considers fully developed natural convection between two vertical isothermal plates (\autoref{fig:buo_schematic}).
The streamwise coordinate, $x$, points downward, and periodic boundary conditions are imposed over a length $L_x=5\delta$.
The plates at $y=0$ and $y=\delta$ are maintained at $T_h$ and $T_c$, respectively; mDBC is used to impose the hydrodynamic boundary conditions.
The hydrostatic contribution is removed, so $\mathbf a_{\mathrm{ext}}=\mathbf 0$ and gravity enters the momentum equation only through the Boussinesq term, evaluated relative to $T_{\mathrm{ref}}=(T_h+T_c)/2$.

Introducing $\eta=y/\delta$ and $\Delta T=T_h-T_c$, the steady analytical temperature and streamwise velocity profiles are
\begin{equation}
    T=T_h-\Delta T\,\eta,\qquad u=-\frac{g\beta\Delta T\,\delta^2}{12\nu} \eta(1-\eta)(1-2\eta).
\end{equation}
The simulations were conducted at a Grashof number $\mathrm{Gr}=g\beta\Delta T\delta^3/\nu^2=920$, a Prandtl number $\mathrm{Pr}=\nu/\alpha=10$ and $\chi=0.05$, with $\alpha=\kappa/(\rho c_p)$.
The liquid is initially at rest, and the analytical temperature profile is prescribed as the initial condition.
The sound speed is set using the maximum speed in the analytical solution, $U_{\max}=\max_y|u(y)|$.

The steady temperature and velocity profiles are compared with the analytical solution.
Spatial convergence is assessed using the relative $L_2$ error in the velocity profile for $N=\delta/\Delta x_\mathrm{ini}=10$, $20$, $40$, and $80$. 

\subsection{Non-isothermal Nusselt falling film}
\label{sec:nusselt_film}

\begin{figure}[htbp]
\centering
\includegraphics[width=0.8\linewidth]{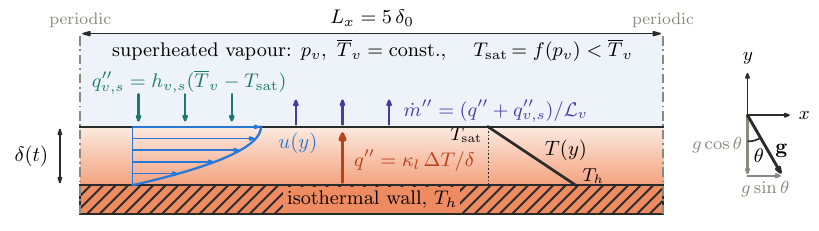}
\caption{Schematic of the periodic falling film heated by the plate and superheated vapour.}
\label{fig:nusselt_schematic}
\end{figure}

The benchmark considers a liquid film, initially of thickness $\delta_0$, flowing down a plate held at temperature $T_h$ and inclined at $\theta\simeq0.1^\circ$ to the horizontal (\autoref{fig:nusselt_schematic}).
Periodic boundary conditions are imposed over a streamwise length of $L_x=5\delta_0$.
The vapour pressure and bulk temperature are held constant.
The vapour is superheated, $\overline T_v>T_{\mathrm{sat}}$, and the plate is warmer than the interface, $\Delta T=T_h-T_{\mathrm{sat}}>0$.

The initial film Reynolds number is $\mathrm{Re}_0=g\sin\theta\,\delta_0^3/(3\nu^2)\simeq7.1$ and the Prandtl number is $\mathrm{Pr}=0.02$.
The simulations were conducted at seven spatial resolutions, $N=\delta_0/\Delta x_\mathrm{ini}=10$, $14$, $20$, $28$, $40$, $56$ and $80$.
The film was initially flat and at rest, with an initial temperature profile $T(y,0)=T_0(y)=(T_h+T_\mathrm{sat})/2$.

First, the simulations were run without phase change until $t\nu/\delta_0^2=5$.
With $\eta=y/\delta_0$, the steady-state analytical temperature and streamwise velocity profiles are
\begin{equation}
    T=T_h-\Delta T\,\eta,\qquad u=\frac{g\sin\theta\,\delta_0^2}{2\nu}\eta(2-\eta).
\end{equation}
The numerical profiles were compared with the analytical solution to verify heat conduction across the film and the shear-free condition at the liquid--vapour interface.

Evaporation was then initiated from the steady state using a Stefan number and heat-flux ratio of
\begin{equation}
    \mathrm{Ste}=\frac{c_{p,\ell}\Delta T}{\mathcal L_v}=0.05,\qquad \Lambda=\frac{h_{v,s}(\overline T_v-T_{\mathrm{sat}})\delta_0} {\kappa_\ell\Delta T}=1.
\end{equation}
At the onset of evaporation, this ratio corresponds to equal heat fluxes reaching the interface from the vapour and the liquid.

The liquid mass and the interfacial heat rates were compared with the transient one-dimensional receding-interface solution derived in Appendix~\ref{app:nusselt_reference}.
The sensitivity of the evaporation rate to particle clustering was also assessed.
The sensible-energy residual was evaluated both with and without the corrective heat source.

\subsection{Wall--ullage thermal relaxation}
\label{sec:wall_ullage_verification}

The benchmark considers a sealed, vapour-filled square cavity with an inner side length of $L=0.5~\mathrm{m}$ and a wall thickness of $\delta_w=0.01L$.
The walls are discretised using SPH particles, and the vapour is represented by the lumped-ullage model.
The outer wall surfaces are adiabatic; the inner surfaces exchange heat with the vapour through a heat-transfer coefficient of $h_{w,v}=150~\mathrm{W\,m^{-2}\,K^{-1}}$.

The initial wall temperature, bulk vapour temperature, and ullage pressure are $T_{w,0}=423.15~\mathrm{K}$, $\overline T_{v,0}=373.15~\mathrm{K}$, and $p_{v,0}=101\,325~\mathrm{Pa}$, respectively.
The wall properties are $\rho_w=1000~\mathrm{kg\,m^{-3}}$, $c_{p,w}=25~\mathrm{J\,kg^{-1}\,K^{-1}}$, and $\kappa_w=25~\mathrm{W\,m^{-1}\,K^{-1}}$.
The vapour is modelled as an ideal gas with $R_v=461.5~\mathrm{J\,kg^{-1}\,K^{-1}}$ and $c_{v,v}=1410~\mathrm{J\,kg^{-1}\,K^{-1}}$.
Because vapour mass and volume remain constant, the ideal-gas equation of state gives
\begin{equation}
    m_v=\frac{p_{v,0}L^2}{R_v\overline T_{v,0}},\qquad p_v(t)=p_{v,0}\frac{\overline T_v(t)}{\overline T_{v,0}}.
    \label{eq:wall_ullage_pressure}
\end{equation}

The wall Biot number, $\mathrm{Bi}_w=h_{w,v}\delta_w/\kappa_w=0.03$, supports the spatially uniform wall-temperature assumption used in the analytical solution.
Introducing the dimensionless temperature as $\Theta=(T-T_{\mathrm{eq}})/(T_{w,0}-\overline T_{v,0})$ and the thermal capacities as $\mathcal C_w=m_wc_{p,w}$ and $\mathcal C_v=m_vc_{v,v}$, the lumped-capacitance solution is
\begin{equation}
    (\Theta_w,\Theta_v)= \frac{(\mathcal C_v,-\mathcal C_w)}{\mathcal C_w+\mathcal C_v} \exp(-t/\tau),
\end{equation}
where the equilibrium temperature $T_{\mathrm{eq}}$ and the relaxation time $\tau$ are derived in Appendix~\ref{app:wall_ullage_reference}.

The mean wall temperature, bulk vapour temperature, and ullage pressure were compared with the analytical solution over time.
Energy conservation was assessed by tracking the combined sensible energy of the wall and vapour throughout the relaxation.

\subsection{Closed-system thermodynamic relaxation}
\label{sec:closed_system_equilibration}

\begin{figure}[htbp]
\centering
\includegraphics[width=0.75\linewidth]{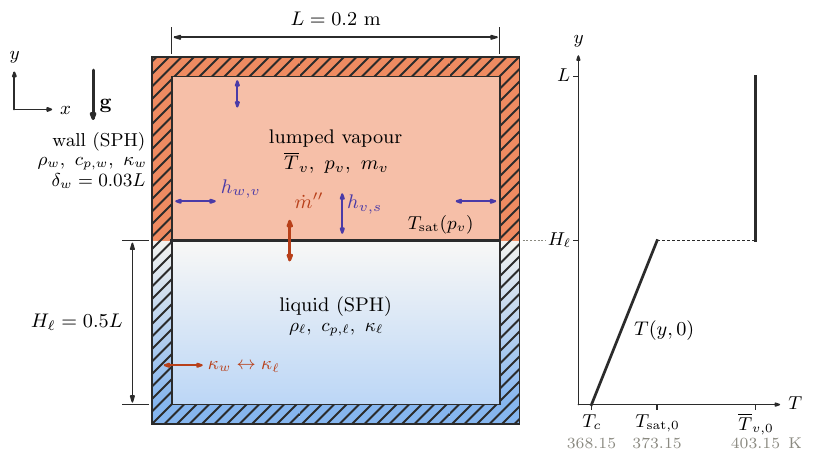}
\caption{Initial temperature distribution and heat and mass exchanges in the closed tank.}
\label{fig:closed_system_schematic}
\end{figure}

The benchmark considers a closed square tank, half filled with water ($H_\ell=0.5L$), with an inner side length of $L=0.2~\mathrm{m}$ and wall thickness $\delta_w=0.03L$ (\autoref{fig:closed_system_schematic}).
The liquid is initially at rest, with a linear temperature profile from $368.15~\mathrm{K}$ at the tank bottom to $T_{\mathrm{sat},0}=373.15~\mathrm{K}$ at the free surface.
The initial vapour pressure is $p_{v,0}=101\,325~\mathrm{Pa}$, and its bulk temperature is $\overline T_{v,0}=403.15~\mathrm{K}$.
Initially, the wetted and dry walls are at the temperatures of the adjacent liquid and vapour, respectively.

The liquid properties are $\rho_{\ell,0}=1000~\mathrm{kg\,m^{-3}}$, $\nu_\ell=10^{-6}~\mathrm{m^2\,s^{-1}}$, and $c_{p,\ell}=4216~\mathrm{J\,kg^{-1}\,K^{-1}}$.
To accelerate thermal relaxation, the liquid thermal conductivity is set to $\kappa_\ell=4505~\mathrm{W\,m^{-1}\,K^{-1}}$.
The wall properties are $\rho_w=2700~\mathrm{kg\,m^{-3}}$, $c_{p,w}=100~\mathrm{J\,kg^{-1}\,K^{-1}}$, and $\kappa_w=500~\mathrm{W\,m^{-1}\,K^{-1}}$.
Water-vapour thermodynamic properties are obtained from CoolProp.
The heat-transfer coefficients at the liquid--vapour and wall--vapour interfaces are $h_{v,s}=50~\mathrm{W\,m^{-2}\,K^{-1}}$ and $h_{w,v}=500~\mathrm{W\,m^{-2}\,K^{-1}}$, respectively.

The reference equilibrium state is determined by conservation of total mass and energy, together with the saturation condition:
\begin{equation}
\begin{aligned}
    m_{\ell,\mathrm{eq}}+m_{v,\mathrm{eq}} &= m_{\ell,0}+m_{v,0},\\
    (m_{\ell,\mathrm{eq}}c_{p,\ell}+m_wc_{p,w})T_{\mathrm{eq}} + m_{v,\mathrm{eq}}u_v^{\mathrm{sat}}(T_{\mathrm{eq}}) &= E_0,\\
    \frac{m_{\ell,\mathrm{eq}}}{\overline\rho_{\ell,0}} +\frac{m_{v,\mathrm{eq}}}{\rho_v^{\mathrm{sat}}(T_{\mathrm{eq}})} &= V_{\mathrm{tot}},\\
    p_{v,\mathrm{eq}} &= p_{\mathrm{sat}}(T_{\mathrm{eq}}),
\end{aligned}
\end{equation}
where the initial total energy is
\begin{equation}
    E_0=m_{\ell,0}c_{p,\ell}\overline T_{\ell,0} +m_wc_{p,w}\overline T_{w,0}+m_{v,0}u_{v,0}.
\end{equation}
The CoolProp reference state is shifted such that the internal energy of saturated liquid at $T_{\mathrm{sat}}(p_{v,0})$ equals $c_{p,\ell}T_{\mathrm{sat}}(p_{v,0})$.
To account for weak hydrostatic compression, the reference solution uses the initial mean liquid density, $\overline\rho_{\ell,0}=m_{\ell,0}/V_{\ell,0}$, calculated from the SPH discretisation.

The final temperature and ullage pressure were compared with the reference equilibrium values.
Mass-conservation error was quantified as the relative change in total mass, $m_\ell+m_v$.
Energy-conservation error was quantified as the absolute change in total energy, normalised by the latent energy associated with the net mass transferred between the phases.

\section{Data-assimilated experimental assessment}
\label{sec:validation}

This test case evaluates the proposed solver within an iterative data-assimilation framework, following the data-fusion approach of \cite{AHIZI2026}.
Experimental measurements are used to estimate the heat-transfer coefficients at the wall--vapour and liquid--vapour interfaces.

\subsection{Experimental setup and procedure}

The experiment considered here was conducted in the laboratory-scale cryogenic tank described in \citep{MARQUES_scaling,marques_physics_integrated_2026}.
It is referred to as test T11, following the numbering of \citet{marques_physics_integrated_2026}.
The tank consists of a quartz block with a square cross-section, 100~mm wide and 134~mm high, housed in a vacuum-insulated cryostat.
The cylindrical inner cavity has a radius of $R=41.5$~mm and a depth of 124~mm.
A copper lid with a 12~mm protrusion reduces the internal height to $H=112$~mm \citep{cantiani_ale_2026}.
External heaters on the upper sidewalls provide controlled heat input to limit vapour condensation.

\begin{figure}[htbp]
    \centering
    \begin{subfigure}[t]{0.46\linewidth}
        \vspace{0pt}
        \centering
        \includegraphics[width=\linewidth]{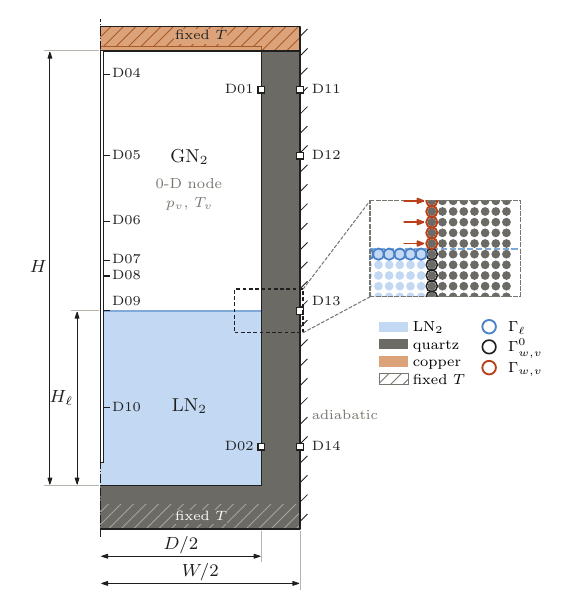}
        \caption{}
        \label{fig:cryosyst_schematic}
    \end{subfigure}
    \hfill
    \begin{subfigure}[t]{0.52\linewidth}
        \vspace{0pt}
        \centering
        \includegraphics[width=\linewidth]{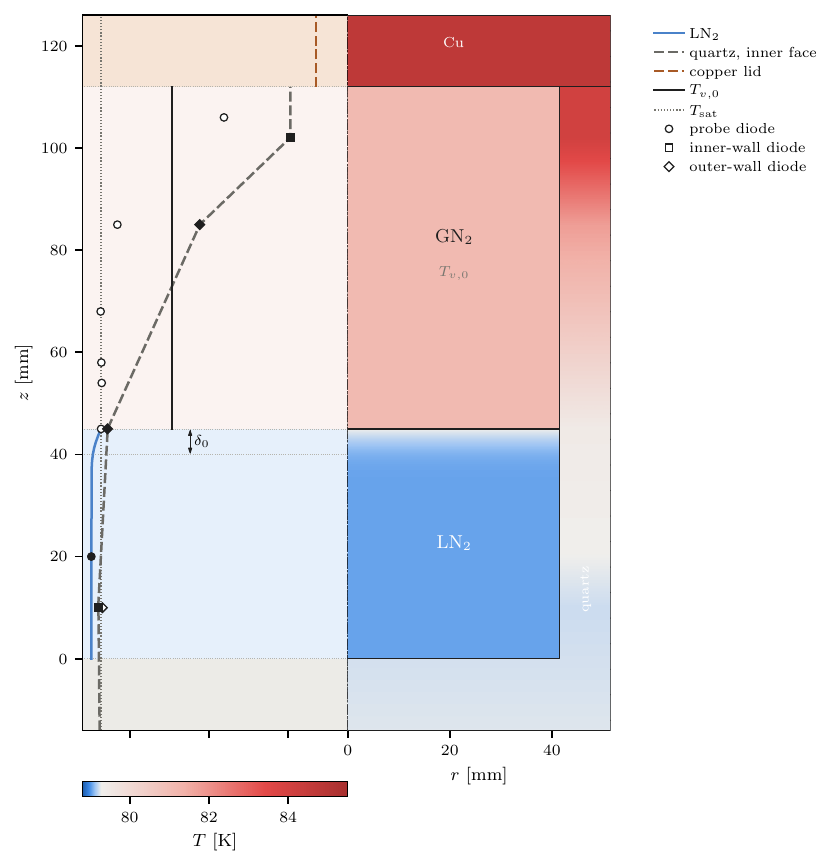}
        \caption{}
        \label{fig:cryosyst_initial_conditions}
    \end{subfigure}
    \caption{Geometry, thermal boundary conditions, and initial temperature field for case T11 ($H_\ell=45.0$~mm).
    (a) Vertical section through the tank axis, showing thermodiode locations and particle discretisation near the contact line.
    Blue rings indicate the free-surface particles $\Gamma_\ell$; black rings indicate the inner wall lining $\Gamma_{w,v}^0$, of which the red-ringed subset $\Gamma_{w,v}$ exchanges heat with the vapour.
    Hatching indicates solids held at fixed temperature; the remaining solids conduct heat, and the outer faces are adiabatic.
    (b) Initial vertical temperature profiles (left) and SPH temperature field $T(r,z,0)$ in an $r$--$z$ half-section (right), compared with thermodiode readings at $t=0$.
    The vapour is at its lumped temperature, $\overline{T}_{v,0}$.}
    \label{fig:cryosyst_setup}
\end{figure}

The vapour pressure is measured using a Kulite CTL-190 transducer with an uncertainty of $\pm3.5$~kPa.
Seven Lakeshore DT-670-SD thermodiodes (D04--D10), mounted on a central probe, measure the fluid temperature with an uncertainty of $\pm22$~mK \citep{MARQUES_scaling}.
The tank geometry and thermodiode locations are shown in \autoref{fig:cryosyst_schematic} (left panel).
These are located at $z=106$, $85$, $68$, $58$, $54$, $45$, and $20$~mm above the cavity floor, respectively.
Additional thermodiodes measure the temperature of the inner quartz wall (D01 and D02, at $z=102$ and $10$~mm) and the outer quartz wall (D12--D14, at $z=85$, $45$, and $10$~mm).

The tank is first purged with gaseous nitrogen and then filled with liquid nitrogen (LN$_2$) to an initial fill ratio of $H_\ell/H=0.40$.
The simulated record covers three stages: self-pressurisation until $t=43.2$~s; active pressurisation, during which nitrogen gas is injected, until $t=108.5$~s; and thermal relaxation until $t=199.8$~s.
During the final stage, the vapour cools and condenses, and the tank pressure decreases.

\subsection{Numerical setup and initial conditions}

The experimental tank is discretised in three dimensions on a regular Cartesian grid.
The reference simulation uses 47\,000 particles (11\,008 liquid and 35\,992 solid particles), with an initial particle spacing of $\Delta x_\mathrm{ini}=2.81$~mm, corresponding to $H_\ell/\Delta x_\mathrm{ini}=16$.
The sensitivity to spatial resolution is assessed at $H_\ell/\Delta x_\mathrm{ini}=24$ and $32$, corresponding to 146\,396 and 362\,856 particles, respectively.
The liquid is initially at rest, with a flat free surface and a hydrostatic density distribution.

The thermal boundary conditions are shown in \autoref{fig:cryosyst_schematic}.
The bulk copper lid is held at 84.7~K, the time-averaged temperature estimated by \citet{marques_physics_integrated_2026} from the cover-heater temperature and upper vapour-diode reading.
The lower half of the quartz base retains its initial temperature distribution.
The quartz above $z=102$~mm is held at the temperature measured by D01, except for the gas-facing particle layer, which exchanges heat with the vapour.
The outer sidewall surfaces are treated as adiabatic, neglecting residual heat ingress through the vacuum insulation.
Heat conduction is resolved in the remaining solid regions, including the inner face of the copper lid and the upper half of the quartz base.
Wetted walls exchange heat with the liquid by conjugate conduction; exposed walls exchange heat with the lumped vapour.

The initial vapour state is specified by the measured pressure, $p_{v,0}$, and reconstructed mean temperature, $\overline{T}_{v,0}$.
The mean temperature is obtained by density-weighted averaging of a temperature field reconstructed from the Laplace equation in the $(r,z)$ plane.
Boundary temperatures are interpolated from the inner-wall measurements, with saturation temperature imposed at the liquid--vapour interface.
The initial vapour mass is calculated from the discrete ullage volume and the CoolProp density at $p_{v,0}$ and $\overline{T}_{v,0}$.
The initial saturation temperature, $T_{\mathrm{sat},0}$, is determined from $p_{v,0}$.

Initial temperatures for the wetted quartz walls and base are interpolated from thermodiode measurements at $t=0$.
The initial temperature of the dry quartz wall’s outer face is interpolated from measurements at D13, D12, and D01.

The liquid temperature measurements are too sparse to resolve the thermal boundary layer beneath the free surface: D09 records the saturation temperature near the interface, while D10 measures the temperature in the bulk liquid.
Since the temperature gradient at the interface determines the liquid-side conductive heat flux and hence influences the phase-change rate, the initial liquid temperature distribution is prescribed as
\begin{equation}
    T_\ell(d,0)=T_{\ell,\mathrm{deep}} +\left(T_{\mathrm{sat},0}-T_{\ell,\mathrm{deep}}\right) \operatorname{erfc}\!\left(\frac{d}{\delta_0}\right),
    \label{eq:cryosyst_liquid_ic}
\end{equation}
where $d$ is the depth below the free surface, $T_{\ell,\mathrm{deep}}$ is the temperature measured at D10, and $\delta_0$ is the initial thermal boundary layer thickness.
The temperature assigned to each liquid particle is obtained by averaging this profile over its corresponding cell.
The value $\delta_0=5$~mm was selected to reproduce the pressure evolution during the self-pressurisation stage ($t<43.2$~s).
For a semi-infinite liquid with its surface maintained at $T_{\mathrm{sat},0}$, this profile corresponds to a diffusion time of $\tau_0=\delta_0^2/(4\alpha_\ell)\approx73$~s.

The reconstructed initial temperature field is shown in \autoref{fig:cryosyst_initial_conditions}.

During active pressurisation, nitrogen gas enters the ullage at a mass flow rate $\dot m_{\mathrm{in}}$ and at the lid temperature.
This rate is a constant fraction, $\chi_p=0.53$, of the measured flow rate, whose mean is 37.5~mg\,s$^{-1}$; the rest is assumed to condense in the supply line.
The value of $\chi_p$ was selected to reproduce the pressure rise measured during the injection.
The injection introduces source terms $\dot m_{\mathrm{in}}$ and $\dot m_{\mathrm{in}}\mathcal{h}^{\mathrm{in}}_v$ in the vapour mass and energy balances, respectively (Eq.~\eqref{eq:gas_balance}), where $\mathcal{h}^{\mathrm{in}}_v$ is the specific enthalpy of the injected gas.
The initial conditions and operating parameters are summarised in \autoref{tab:cryosyst_validation_case}.

\begin{table}[htbp]
\centering
\caption{Initial conditions and operating parameters for case T11.}
\label{tab:cryosyst_validation_case}
\begin{tabular}{@{}lcrl@{}}
\toprule
Parameter & Symbol & Value & Unit \\
\midrule
Initial liquid fill level & $H_{\ell,0}$ & 45.0 & $\mathrm{mm}$ \\
Initial ullage pressure & $p_{v,0}$ & 126.3 & $\mathrm{kPa}$ \\
Initial mean vapour temperature & $\overline{T}_{v,0}$ & 81.08 & $\mathrm{K}$ \\
Initial saturation temperature & $T_{\mathrm{sat},0}$ & 79.27 & $\mathrm{K}$ \\
Deep-liquid temperature (D10) & $T_{\ell,\mathrm{deep}}$ & 79.03 & $\mathrm{K}$ \\
Lid temperature & $T_{cu}$ & 84.7 & $\mathrm{K}$ \\
Initial thermal boundary layer thickness & $\delta_0$ & 5.0 & $\mathrm{mm}$ \\
Pressurisation duration & $\tau_{\text{press}}$ & 65.3 & $\mathrm{s}$ \\
Mean mass flow rate entering the ullage & $\overline{\dot m_{\mathrm{in}}}$ & 19.9 & $\mathrm{mg\,s^{-1}}$ \\
\bottomrule
\end{tabular}
\end{table}

The SPH simulations use an artificial speed of sound of $c_0=7.5$~m/s, a polytropic exponent of $\gamma=7$, a density-diffusion coefficient of 0.01, and a smoothing length of $h=\sqrt{3}\,\Delta x_\mathrm{ini}$.
The Boussinesq approximation uses $\beta=5.845\times10^{-3}$~K$^{-1}$ and $T_{\mathrm{ref}}=T_{\ell,\mathrm{deep}}$.
Liquid and solid thermophysical properties are assumed constant (\autoref{tab:cryosyst_material_properties}); vapour properties are evaluated using CoolProp as the ullage state evolves.

\begin{table}[htbp]
\centering
\caption{Thermophysical properties of the liquid and solids used for case T11.}
\label{tab:cryosyst_material_properties}
\begin{tabular}{@{}lrrr@{}}
\toprule
Material & $\rho$ [$\mathrm{kg\,m^{-3}}$] & $c_p$ [$\mathrm{kJ\,kg^{-1}\,K^{-1}}$] & $\kappa$ [$\mathrm{W\,m^{-1}\,K^{-1}}$] \\
\midrule
LN$_2$ & 795.4 & 2.056 & 0.1401 \\
Quartz & 2665 & 0.195 & 0.503 \\
Copper & 9000 & 0.205 & 529 \\
\bottomrule
\end{tabular}
\end{table}

\subsection{Iterative data assimilation of vapour-side heat-transfer coefficients}
\label{sec:vapor_closure}

The data-assimilation procedure couples the SPH--ullage solver with an augmented extended Kalman filter (AEKF), following \citet{AHIZI2026}.
The filter uses measured ullage pressure and reconstructed mean vapour temperature to estimate the heat-transfer coefficients at the liquid interface ($h_{v,s}$), copper lid ($h_{cu}$), and exposed quartz wall ($h_{qz}$).
To limit computational cost, the filter operates on the lumped ullage model, with time-dependent boundary conditions supplied by the SPH solver.

The heat-transfer coefficients are represented as corrections to empirical natural-convection correlations \citep{marques_2023,marques_physics_integrated_2026}.
Three closure parameters, $\theta_j$, are added to the lumped-model state vector, giving $\mathbf{s}=[\overline{T}_v,m_v,\theta_{v,s},\theta_{cu},\theta_{qz}]^{\mathsf T}$.
The coefficients are then
\begin{equation}
    h_j=\bigl[1+\mathrm{ELU}(\theta_j)\bigr]\,h_j^{\mathrm{corr}},
    \label{eq:htc_elu_map}
\end{equation}
where $\mathrm{ELU}$ is the exponential linear unit with unit shape parameter.
This mapping keeps $h_j$ positive and recovers the reference correlation, $h_j^{\mathrm{corr}}$, when $\theta_j=0$.

Reference coefficients are calculated using natural-convection correlations for horizontal plates \citep{mcadams_1954} at the liquid interface and copper lid, and a vertical plate correlation \citep{churchill_chu_1975} at the exposed quartz wall:
\begin{equation}
    \mathrm{Nu}_j=
    \begin{cases}
        0.27\mathrm{Ra}_j^{1/4},
        & \text{liquid interface and copper lid},\\[1ex]
        \left[0.825+\dfrac{0.387\mathrm{Ra}_j^{1/6}}
        {\bigl[1+(0.492/\mathrm{Pr}_v)^{9/16}\bigr]^{8/27}}\right]^2,
        & \text{exposed quartz wall},
    \end{cases}
    \label{eq:cryosyst_heat_transfer_correlations}
\end{equation}
where $\mathrm{Ra}_j=g\beta_v|\overline{T}_j-\overline{T}_v| L_j^3/(\nu_v\alpha_v)$, $\mathrm{Pr}_v=\nu_v/\alpha_v$, and $h_j^{\mathrm{corr}}=\mathrm{Nu}_j\kappa_v/L_j$.
The surface temperature, $\overline{T}_j$, is $T_{\mathrm{sat}}$ at the liquid interface and the mean exposed-wall temperature ($\overline{T}_{cu}$ or $\overline{T}_{qz}$) at the copper lid or quartz wall, respectively.
The characteristic length is the area-to-perimeter ratio, $L_{v,s}=L_{cu}=R/2$, for the liquid interface and copper lid, and the exposed-wall height, $L_{qz}=H-H_\ell$, for the quartz wall.
The corrections are intended to capture effects not represented by the correlations, including thermal stratification and injection-induced ullage circulation.

The procedure begins with a coupled SPH--ullage simulation using the reference correlations ($\theta_j=0$).
It records the temperatures and effective exchange areas of exposed-wall particles, $\Gamma_{w,v}$, and free-surface particles, $\Gamma_\ell$, along with the liquid-side conduction distances and ullage volume, $V_v$.
These time-dependent quantities are then supplied to the lumped model during assimilation.

The closure parameters follow a constant-evolution model, $\mathrm{d}\theta_j/\mathrm{d}t=0$, with process noise allowing them to vary over time.
Every 0.5~s, the filter uses the observations $p_v$ and $\overline{T}_v$ to update the state vector $\mathbf{s}$.
Observation errors are assumed uncorrelated, with a measurement-noise covariance $\mathbf{R}=\operatorname{diag}(\sigma_p^2,\sigma_T^2)$.
The standard deviations are $\sigma_p=636$~Pa and $\sigma_T=0.1$~K; the latter accounts for uncertainty in reconstructing mean vapour temperature from sparse measurements.

Because heat-transfer mechanisms may differ substantially between self-pressurisation, active pressurisation, and thermal relaxation \citep{AHIZI2026}, assimilation is performed separately for each stage.
Within each stage, the filter is followed by a Rauch--Tung--Striebel backward pass, so that the estimates at each instant use all the observations of that stage.
The final vapour state $(\overline{T}_v,m_v)$ is passed to the next stage.
Multiple filter runs use different random initialisations of the closure parameters $\theta_j$.
The lumped model is then integrated with the estimated coefficients, and the estimates with the lowest root-mean-square errors in pressure and mean vapour temperature are retained.

The estimated corrections are then introduced in a new coupled SPH--ullage simulation, which updates the inputs to the lumped model.
The procedure can be repeated until the pressure and mean vapour temperature histories change negligibly between successive simulations.
A single iteration is carried out in this work.

\section{Verification results}\label{sec:results}

This section presents the results of the five cases of Section~\ref{sec:verification_cases}, in the same order.
The first three cases concern the SPH formulation.
The sloshing tank is used to select the detection threshold and the area estimator, the vertical channel to verify the buoyancy coupling, and the falling film to verify the thermal condition at the free surface and the phase-change treatment.
The last two cases verify the coupling with the lumped ullage, first without and then with phase change.

\subsection{Isothermal sloshing in a rectangular tank}
\label{sec:res_sloshing}

Three aspects of this case are discussed.
The first is the response of the free surface to the forcing, which is compared with the experiment and with two reference models.
The second is the clustering of particles at the free surface, which guides the choice of the detection threshold $\hat{\xi}_\mathrm{lim}$.
The third is the estimation of the free-surface area, for which the three estimators of Section~\ref{sec:interface_geometry} are compared and one is retained for the rest of this work.
\par
\begin{figure}[htbp]
    \includegraphics[width=\linewidth]{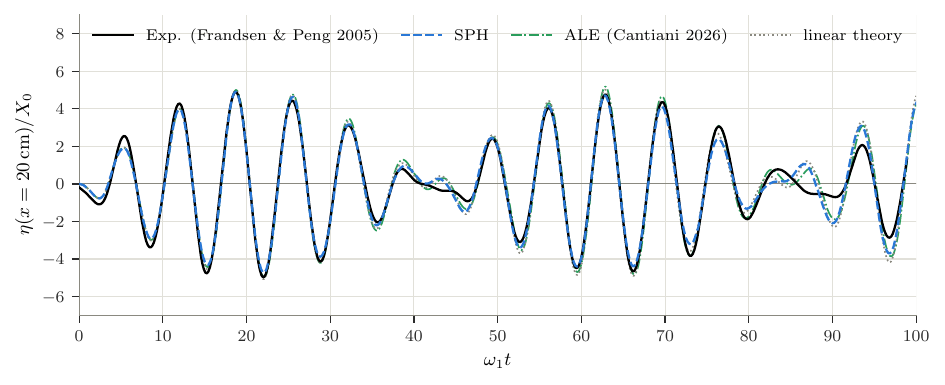}
    \caption{Non-dimensional free-surface elevation measured at a probe 20~cm from the wall of a rectangular tank subjected to harmonic excitation ($X_0=0.006W$, $\omega=0.85\omega_1$). The experiment is shown by the solid line, the SPH simulation by the dashed line, the arbitrary Lagrangian--Eulerian method \citep{cantiani_ale_2026} by the dash-dotted line, and linear potential-flow theory by the dotted line.}
    \label{fig:frandsen_wave_elevation}
\end{figure}

\medskip\noindent\textbf{Free-surface response.}
\autoref{fig:frandsen_wave_elevation} compares the SPH wave elevation with measurements from \citet{frandsen_peng_2005}, a two-dimensional arbitrary Lagrangian--Eulerian (ALE) solution from \citet{cantiani_ale_2026} at the same probe position, and linear potential-flow theory.
The SPH simulation captures the beating caused by the superposition of the tank’s natural and forced sloshing responses.
SPH and ALE agree slightly better with the measurements than the linear model, with normalised RMS errors of 0.177, 0.175, and 0.206, respectively.
Agreement is particularly good up to $\omega_1t\approx70$.
As the amplitude decays towards the second beat node ($70<\omega_1t<80$), SPH and the linear model underpredict crest and trough magnitudes by 6--30\%, while ALE remains within 3\% of the measured values.
For $\omega_1t>90$, all three models appear to overpredict the sloshing amplitude, suggesting that the discrepancy is not specific to SPH.

The RMS difference between wave elevations at $H/\Delta x_\mathrm{ini}=120$ and 240, normalised by the RMS elevation at the finer resolution, is 2.9\%.
This indicates limited sensitivity to particle spacing over the refinement range tested.

\par
\begin{figure}[htbp]
    \centering
    \begin{subfigure}{\linewidth}
        \centering
        \includegraphics[width=0.95\linewidth]{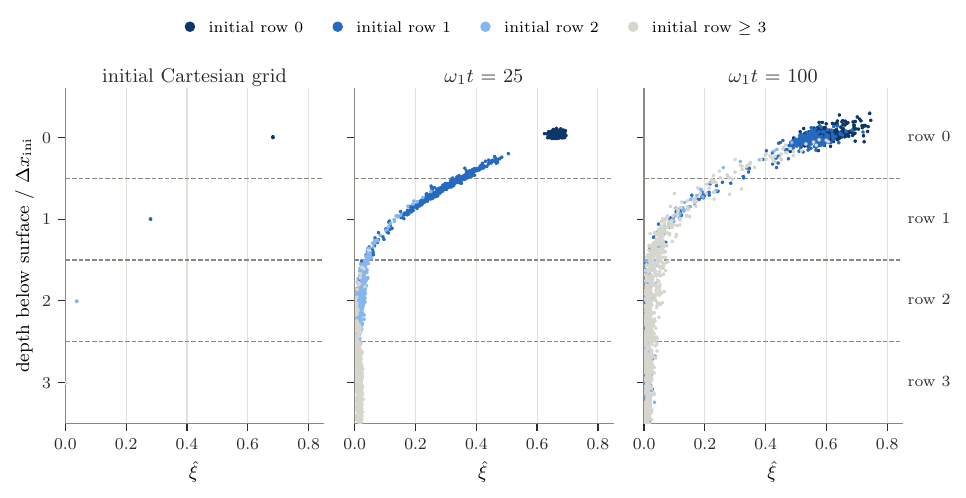}
        \caption{}
        \label{fig:static_detection_rows}
    \end{subfigure}
    \begin{subfigure}[b]{0.49\linewidth}
        \centering
        \includegraphics[width=\linewidth]{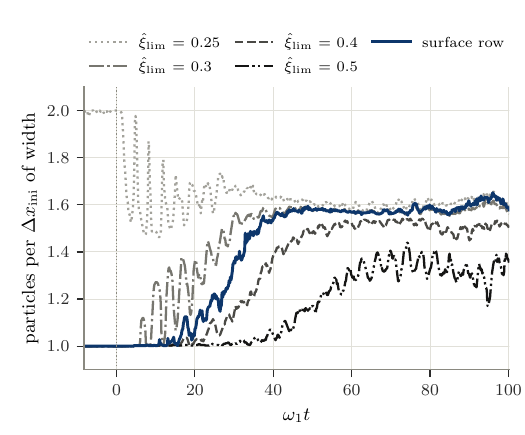}
        \caption{}
        \label{fig:static_detection_count}
    \end{subfigure}
    \begin{subfigure}[b]{0.49\linewidth}
        \centering
        \includegraphics[width=\linewidth]{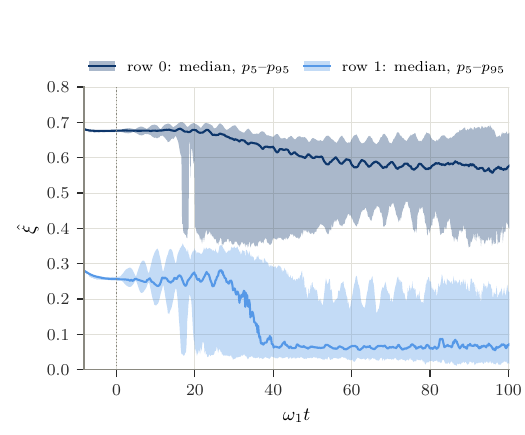}
        \caption{}
        \label{fig:static_detection_gap}
    \end{subfigure}
    \caption{Free-surface detection in the sloshing tank. (a) Kernel-support deficiency, $\hat{\xi}_i$, versus depth normalised by $\Delta x_\mathrm{ini}$ for the initial Cartesian grid (left) and at $\omega_1t=25$ (middle) and 100 (right). Colours denote initial particle rows; dashed lines separate rows 0--3. (b) Surface-row and detected-particle counts per $\Delta x_\mathrm{ini}$ of tank width for $\hat{\xi}_\mathrm{lim}=0.25$, 0.3, 0.4, and 0.5. (c) Median $\hat{\xi}_i$ in current rows 0 and 1; shading spans the 5th--95th percentile range.}
    \label{fig:static_detection}
\end{figure}

\medskip\noindent\textbf{Free-surface clustering and detection.}
The SPH free-surface profile is reconstructed by fitting a cosine expansion to the highest fluid-particle positions across the tank.
This reference profile is used to calculate particle depths and assess the area estimators.
Particles within $0.5\Delta x_\mathrm{ini}$ of the profile are classified as belonging to the ``free-surface row.'' \autoref{fig:static_detection_rows} plots $\hat{\xi}_i$ against depth below the free surface; colours indicate each particle's row in the initial lattice.

Initially, kernel-support deficiency is stratified by particle row: $\hat{\xi}_i=0.68$ in the top row, 0.28 in row 1, about 0.04 in row 2, and 0 in deeper rows.
By $\omega_1t=25$, subsurface particles have migrated towards the free surface, producing a continuous distribution of $\hat{\xi}_i$.
Some particles initially in row 1 enter the free-surface row with $\hat{\xi}_i\approx0.4$--0.5, while the original surface particles remain clustered around $\hat{\xi}_i\approx0.65$--0.68.
This migration begins to increase the surface-row population at $\omega_1t\approx18$ (\autoref{fig:static_detection_count}) and broadens the row's $\hat{\xi}_i$ distribution (\autoref{fig:static_detection_gap}).

The surface-row density increases until $\omega_1t\approx40$, then stabilises at nearly 1.6 particles per $\Delta x_\mathrm{ini}$ of tank width—about 60\% above the initial lattice density.
The median $\hat{\xi}_i$ falls to about 0.58 in the surface row and from about 0.28 to 0.07 in the current row 1.
Both distributions remain broad.

These results guide the choice of detection threshold, $\hat{\xi}_\mathrm{lim}$.
Thresholds below 0.28 also flag particles below the free surface in the initial regular lattice, setting a practical lower bound.
A threshold of 0.3 recovers the final surface-row density, but the broadened $\hat{\xi}_i$ distribution during early particle rearrangement can cause particles in lower rows to be misclassified.
A threshold of 0.5 avoids this early overcount but misses many particles in the final free-surface population, yielding only about 1.3--1.4 particles per $\Delta x_\mathrm{ini}$ of tank width.
The intermediate value $\hat{\xi}_\mathrm{lim}=0.4$ is therefore used.
It slightly undercounts the stabilised surface row (about 1.5 particles per $\Delta x_\mathrm{ini}$ of tank width) while limiting the detection of subsurface particles.

\par
\begin{figure}[htbp]
    \centering
    \includegraphics[width=0.8\linewidth]{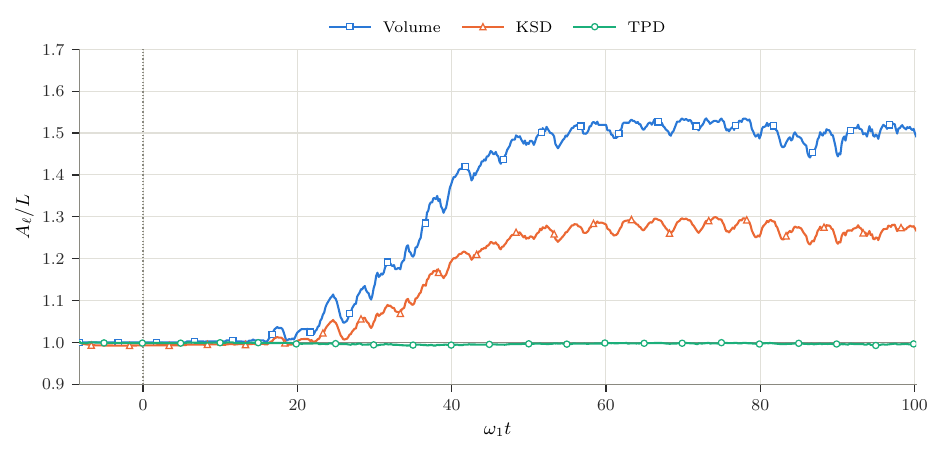}
    \caption{Free-surface length estimated by the three effective-area strategies, normalised by the reconstructed length $L(t)$, with $\hat{\xi}_\mathrm{lim}=0.4$. Volume, KSD and TPD denote volume-based, kernel-support deficiency and tangential particle density weighting, respectively. The dotted line marks the start of acceleration; for $\omega_1t<0$, the liquid is at rest under gravity.}
    \label{fig:frandsen_area}
\end{figure}

\medskip\noindent\textbf{Free-surface area estimation.}
\autoref{fig:frandsen_area} compares the total effective length, $A_{\Gamma_\ell}$, estimated using the three area-weighting strategies at $\hat{\xi}_\mathrm{lim}=0.4$, with the arc length, $L(t)$, of the fitted cosine profile.
The fitted length differs from the linear potential-flow result by less than 0.1\%.

Before appreciable clustering ($\omega_1 t\leq18$), all three strategies give $A_{\Gamma_\ell}(t)\approx L(t)$.
During the initial rest phase, the KSD estimate is about 0.7\% below the reference.
As subsurface particles enter the surface row, the volume-based estimate rises with the particle density, as shown in \autoref{fig:static_detection_count}.

KSD weighting reduces the overestimate: the mean normalised length is 1.27 over $50\leq\omega_1t\leq100$, compared with 1.51 for volume weighting.
Because migrating particles have lower kernel-support deficiency than the original surface particles, KSD assigns them smaller areas.
This only partly offsets the increase in surface-particle population.

TPD weighting yields a mean normalised length of 0.997, with values from 0.989 to 0.999 over the simulation—an error of about 1\% or less.
This accuracy persists even though, at $\hat{\xi}_\mathrm{lim}=0.4$, the detected fraction of geometric surface-row particles averages 0.94 and falls to 0.80 during migration.
A missed particle lowers the tangential number density, $n_{s,k}$, of nearby detected particles.
Their assigned areas then increase through Eq.~\eqref{eq:tcd_area}, partly compensating for the missed particle.

TPD weighting is therefore used to estimate the liquid free-surface exchange area in the remainder of this study.

\subsection{Natural convection in a vertical channel}
\label{sec:res_buoyancy}

\begin{figure}[htbp]
    \centering

    \begin{subfigure}{0.44\linewidth}
        \centering
        \includegraphics[width=\linewidth]{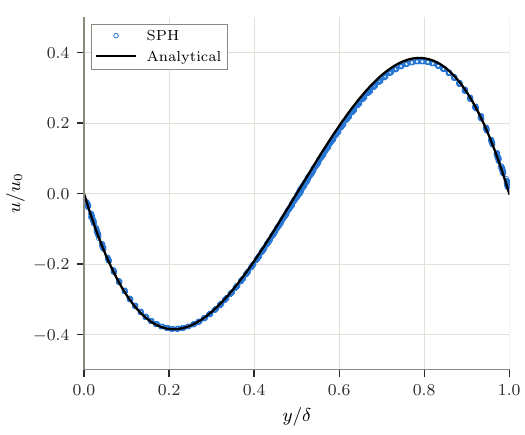}
        \caption{}
        \label{fig:buo_vel}
    \end{subfigure}
    \begin{subfigure}{0.44\linewidth}
        \centering
        \includegraphics[width=\linewidth]{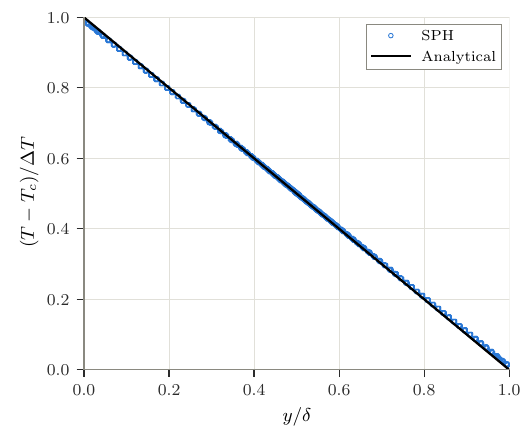}
        \caption{}
        \label{fig:buo_temp}
    \end{subfigure}
    \caption{Buoyancy-driven channel profiles from SPH simulations (blue circles) and analytical solutions (solid black lines). (a) Streamwise velocity, normalised by $u_0=g\beta\Delta T\delta^2/(48\nu)$. (b) Temperature, normalised by $\Delta T=T_h-T_c$. Both profiles are plotted against the normalised wall-normal coordinate, $\hat{y}=y/\delta$.}
    \label{fig:buo_profiles}
\end{figure}

\autoref{fig:buo_profiles} shows the steady-state velocity and temperature profiles at the finest particle spacing, $\Delta x_\mathrm{ini}=\delta/80$.
The SPH solution closely matches the analytical profiles: buoyant flow rises near the heated wall and descends near the cold wall, while the temperature varies linearly across the channel.

Velocity convergence is quantified by the relative $L_2$ error between the numerical and analytical streamwise velocity profiles:
\begin{equation}
\varepsilon_2(u)=\left[
\frac{\sum_i\left(u_i-u_{\mathrm{ana}}(y_i)\right)^2}{\sum_iu_{\mathrm{ana}}^2(y_i)}\right]^{1/2}.
\end{equation}

\begin{figure}[htbp]
    \centering
    \includegraphics[width=0.95\linewidth]{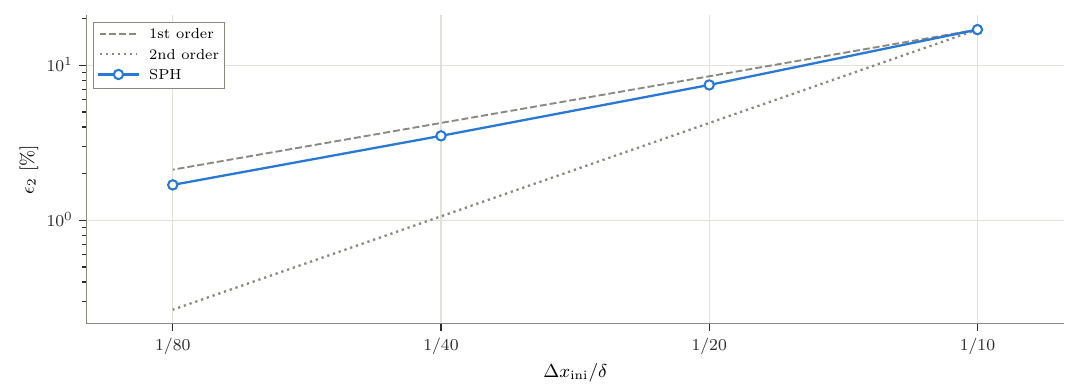}
    \caption{Particle-convergence behaviour for the buoyancy-driven channel benchmark. Relative $L_2$ error in the steady-state streamwise velocity profile versus particle spacing, $\Delta x_\mathrm{ini}/\delta$, for $\delta/\Delta x_\mathrm{ini}=10$, 20, 40, and 80. First- and second-order reference slopes are shown for comparison.}
    \label{fig:buo_convergence}
\end{figure}

At $\delta/\Delta x_\mathrm{ini}=80$, the error is 1.6\%.
As shown in \autoref{fig:buo_convergence}, it decreases monotonically with refinement, with an observed convergence rate of approximately 1.1.
This is consistent with the first-order accuracy of SPH conduction with isothermal boundaries \citep{cleary_monaghan_conduction} and the at-most first-order accuracy of mDBC velocity near walls \citep{english_modified_2022}.

\subsection{Non-isothermal Nusselt falling film}
\label{sec:res_nusselt_film}

The non-evaporating film is first considered to verify the thermal and hydrodynamic conditions at the free surface.
The evaporation stage is used to assess the three interfacial area estimators against the reference solution (Appendix~\ref{app:nusselt_reference}), their spatial convergence, and the effect of the sensible-energy correction.

\par
\begin{figure}[htbp]
\centering
\begin{subfigure}{0.49\linewidth}
    \centering
    \includegraphics[width=\linewidth]{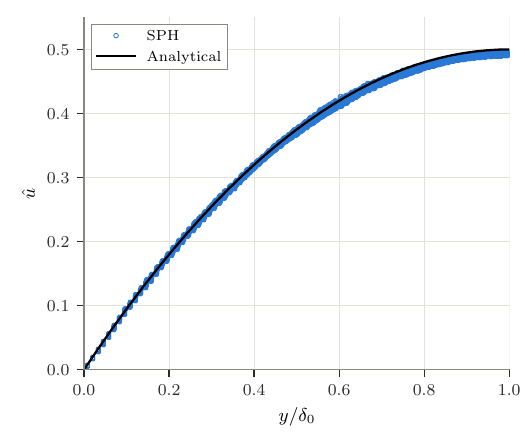}
    \caption{}
    \label{fig:nusselt_noevap_vel}
\end{subfigure}
\begin{subfigure}{0.49\linewidth}
    \centering
    \includegraphics[width=\linewidth]{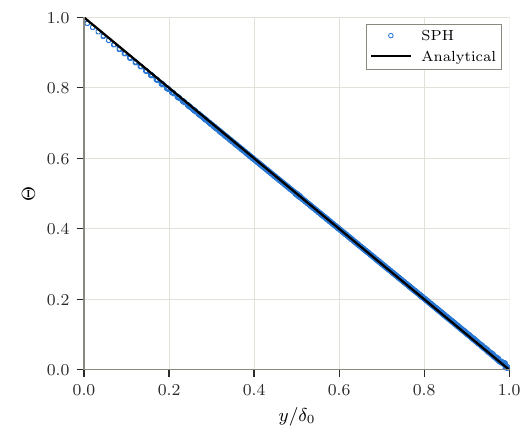}
    \caption{}
    \label{fig:nusselt_noevap_temp}
\end{subfigure}
\caption{Steady-state profiles for the non-evaporating Nusselt film. SPH results (blue circles) are compared with the analytical solution (solid black lines). (a) Dimensionless streamwise velocity, $\hat{u}=u\nu/(g\sin\theta\,\delta_0^2)$. (b) Dimensionless temperature, $\Theta=(T-T_{\mathrm{sat}})/\Delta T$. Both are plotted against the normalised wall-normal coordinate, $\hat{y}=y/\delta_0$.}
\label{fig:nusselt_noevap_profiles}
\end{figure}

\medskip\noindent\textbf{Non-evaporating film.}
\label{sec:nusselt_non_evaporating}
\autoref{fig:nusselt_noevap_profiles} compares the steady-state velocity and temperature profiles at the finest resolution ($\Delta x_\mathrm{ini}=\delta_0/80$) with the analytical solution.
The relative $L_2$ errors are 0.97\% for velocity and 0.77\% for temperature.
The temperature agreement confirms that the Robin-type boundary condition reproduces heat conduction towards the saturated interface.

A local quadratic fit to the normalised velocity profile near the free surface gives $\partial \hat{u}/\partial \hat{y}|_{\hat{y}=1}=2.0\times10^{-3}$.
This corresponds to a residual interfacial shear stress equal to 0.20\% of the wall shear stress.
The SPH solution therefore recovers the shear-free condition without imposing it explicitly: kernel-support truncation at the free surface removes viscous interactions with particles above the interface.

\begin{figure}[htbp]
    \centering
    \includegraphics[width=\linewidth]{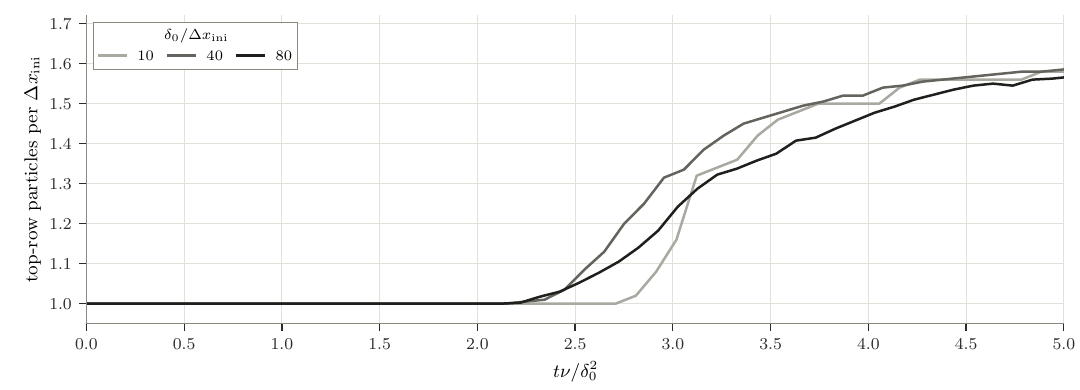}
    \caption{Free-surface particle density during the non-evaporating stage versus dimensionless viscous time, $t\nu/\delta_0^2$, for $\delta_0/\Delta x_\mathrm{ini}=10$, 40, and 80.}
    \label{fig:film_crowding_history}
\end{figure}

As in the isothermal sloshing benchmark, free-surface particle clustering affects the estimated interfacial area and, consequently, heat and mass transfer during evaporation.
\autoref{fig:film_crowding_history} shows the surface-particle density during the non-evaporating stage.
Clustering begins at $t\nu/\delta_0^2\simeq2.5$ at all three resolutions ($\delta_0/\Delta x_\mathrm{ini}=10$, 40, and 80).
By $t\nu/\delta_0^2\simeq5$, the density stabilises at 1.56--1.59 particles per initial spacing, $\Delta x_\mathrm{ini}$, closely matching the sloshing benchmark.
This steady-state solution provides the initial condition for the evaporating-film simulations.

\par
\begin{figure}[htbp]
    \centering
    \begin{subfigure}{0.49\linewidth}
        \centering
        \includegraphics[width=\linewidth]{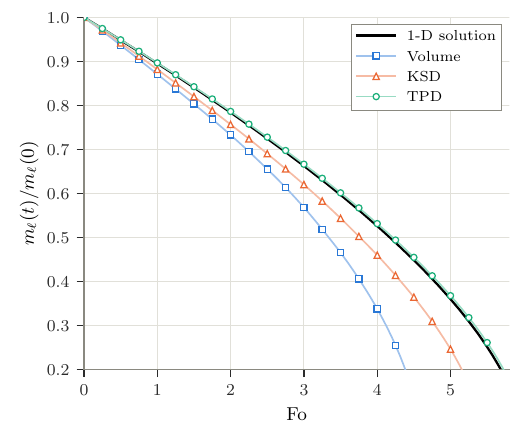}
        \caption{}
        \label{fig:nusselt_evap_mass}
    \end{subfigure}
    \begin{subfigure}{0.49\linewidth}
        \centering
        \includegraphics[width=\linewidth]{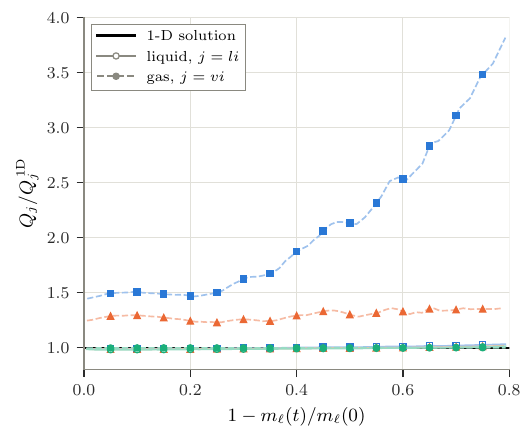}
        \caption{}
        \label{fig:nusselt_evap_flux}
    \end{subfigure}
    \caption{Evaporating Nusselt film at $\delta_0/\Delta x_\mathrm{ini}=80$. Comparison between the volume-based (blue squares), KSD (orange triangles) and TPD (green circles) area estimators and the reference solution (solid black line). (a) Normalised liquid mass $m_\ell(t)/m_\ell(0)$ as a function of the Fourier number. (b) Liquid-side (solid lines, open symbols) and vapour-side (dashed lines, filled symbols) interfacial heat rates, $\dot Q_{\ell,s}$ and $\dot Q_{v,s}$, normalised by their reference values at the same liquid mass, as a function of the evaporated mass fraction $1-m_\ell(t)/m_\ell(0)$.}
    \label{fig:nusselt_evap}
\end{figure}

\medskip\noindent\textbf{Evaporating film.}
\label{sec:nusselt_evaporating}
\autoref{fig:nusselt_evap} compares the liquid-mass evolution and interfacial heat rates obtained with the three area estimators at the finest resolution ($\delta_0/\Delta x_\mathrm{ini}=80$) against the transient one-dimensional solution in Appendix~\ref{app:nusselt_reference}.

With TPD weighting, the liquid mass closely follows the reference solution throughout the simulation (\autoref{fig:nusselt_evap_mass}).
The evaporated mass is underestimated by approximately 1.1\%, while the time required for the liquid mass to reach 20\% of its initial value differs from the reference by less than 0.7\%.

The volume-based and KSD estimators overpredict the evaporation rate from the onset of evaporation, by about 24\% and 13\% at $\mathrm{Fo}=\alpha_\ell t/\delta_0^2=1$, respectively.
The relative error in evaporated mass grows over time, reaching 40\% at $\mathrm{Fo}=4$ for volume weighting and 18\% at $\mathrm{Fo}=5$ for KSD.
Accordingly, the liquid mass reaches 20\% of its initial value 23\% and 9\% earlier than in the reference solution, respectively.

Film thinning compounds the evaporation-rate overprediction by reducing thermal resistance and increasing conductive heat flux to the free surface.
To separate area-estimator effects from those of film thickness, \autoref{fig:nusselt_evap_flux} compares interfacial heat rates with reference values at the same liquid mass.

The liquid-side heat rate, $\dot Q_{\ell,s}$, remains within 2\% of the reference with KSD and TPD weighting, and within 3\% with volume weighting.
At a given film thickness, conduction through the liquid primarily limits this heat rate.
Overestimating the exchange area is therefore largely offset by a smaller temperature difference between the free-surface particles and the saturated interface.
At $m_\ell/m_\ell(0)=0.4$, for example, the volume-based area is 2.5 times the TPD estimate, while the mean surface-particle temperature excess above $T_{\mathrm{sat}}$ is only $0.004\,\Delta T$, compared with $0.010\,\Delta T$ for TPD weighting.

On the vapour side, the imposed heat flux per unit area, $h_{v,s}(\overline T_v-T_{\mathrm{sat}})$, is constant.
Thus, relative error in exchange area translates directly into relative error in $\dot Q_{v,s}$.
The error remains below 0.4\% with TPD weighting; KSD overpredicts the heat rate by 23--36\%.
With volume weighting, the overprediction grows from 50\% at evaporation onset to 280\% by the end of the simulation, as film thinning brings more particles into the detected free surface.

Spatial convergence is assessed across the seven particle spacings introduced in Section~\ref{sec:nusselt_film}, using both self-convergence and comparison with the reference solution.

\begin{figure}[htbp]
    \centering
    \begin{subfigure}{0.49\linewidth}
        \centering
        \includegraphics[width=\linewidth]{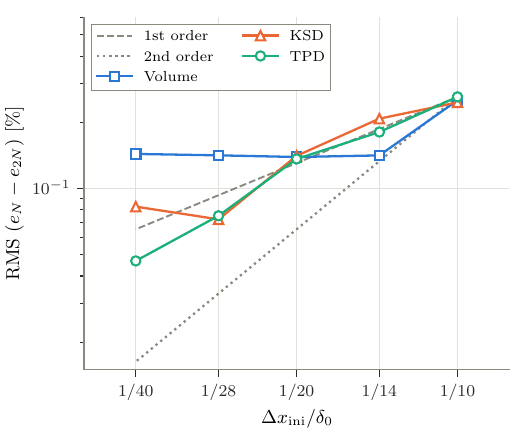}
        \caption{}
        \label{fig:nusselt_self_convergence}
    \end{subfigure}
    \begin{subfigure}{0.49\linewidth}
        \centering
        \includegraphics[width=\linewidth]{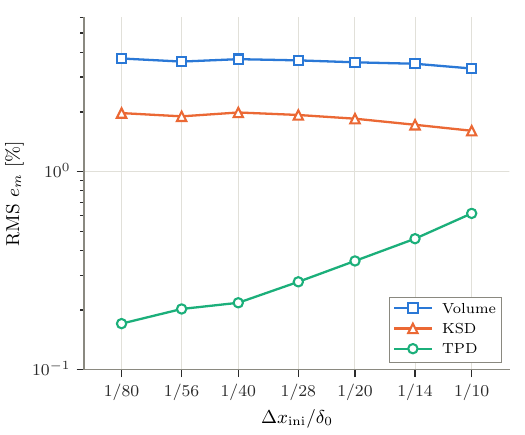}
        \caption{}
        \label{fig:nusselt_reference_convergence}
    \end{subfigure}
    \caption{Spatial convergence of the evaporating Nusselt film for the volume-based, KSD and TPD area estimators, with $N=\delta_0/\Delta x_\mathrm{ini}=10$, 14, 20, 28, 40, 56 and 80. The error $e_m=m_\ell(t)/m_\ell(0)-m_\mathrm{ref}(\mathrm{Fo})$ is expressed as a percentage of the initial liquid mass, and its RMS is evaluated over $0<\mathrm{Fo}\leq2.5$. (a) Self-convergence, quantified by the RMS difference $e_N-e_{2N}$ between resolutions $N$ and $2N$ and plotted at the coarser spacing of each pair. First- and second-order reference slopes are included for comparison. (b) Convergence towards the reference solution, quantified by the RMS of $e_m$ as a function of the normalised particle spacing $\Delta x_\mathrm{ini}/\delta_0$.}
    \label{fig:nusselt_convergence}
\end{figure}

\autoref{fig:nusselt_self_convergence} shows the RMS difference between liquid-mass histories at resolutions $N$ and $2N$, with $N=\delta_0/\Delta x_\mathrm{ini}$.
TPD weighting gives an average convergence order of 1.2, close to the first-order rate observed in Section~\ref{sec:res_buoyancy}.
KSD gives a comparable order of 0.9 up to $N=28$, whereas volume weighting shows no further convergence beyond $N=14$.

However, only TPD weighting converges towards the reference solution (\autoref{fig:nusselt_reference_convergence}).
Its RMS error falls from 0.62\% to 0.17\% of the initial liquid mass.
The local convergence order is 0.7--0.9 up to $N=40$, then decreases at finer resolutions, giving an average order of 0.6.
The RMS errors for volume and KSD weighting remain at 3.3--3.7\% and 1.6--2.0\%, respectively.
Their persistence under refinement is consistent with particle clustering at all resolutions, where surface-particle density reaches 1.56--1.60 particles per $\Delta x_\mathrm{ini}$.

Finally, the sensible-energy correction in Eq.~\eqref{eq:pc_heat_source} is assessed by comparing simulations with and without it.
The change in the sensible energy of the liquid, relative to the saturation temperature, is
\begin{equation}
    \Delta E_\theta(t)=c_p\sum_{i\in\Omega_\ell}\bigl[m_i(t)\bigl(T_i(t)-T_{\mathrm{sat}}\bigr)-m_i(0)\bigl(T_i(0)-T_{\mathrm{sat}}\bigr)\bigr].
\end{equation}

This change should equal the net heat supplied to the liquid through the heated wall and free surface.
The sensible-energy-balance residual, normalised by the liquid's initial sensible energy, is therefore
\begin{equation}
    \varepsilon_\theta(t)=\frac{\Delta E_\theta(t)-\int_0^t\left(\dot Q_{w,\ell}-\dot Q_{\ell,s}\right)\mathrm{d}t}{\sum_{i\in\Omega_\ell} m_i(0)\,c_p\,\Delta T/2},
\end{equation}
where $\dot Q_{w,\ell}$ is the heat-transfer rate from the heated wall to the liquid.
Both rates are calculated from the SPH solver's discrete wall-conduction and free-surface Robin terms.

\begin{figure}[htbp]
    \centering
    \includegraphics[width=\linewidth]{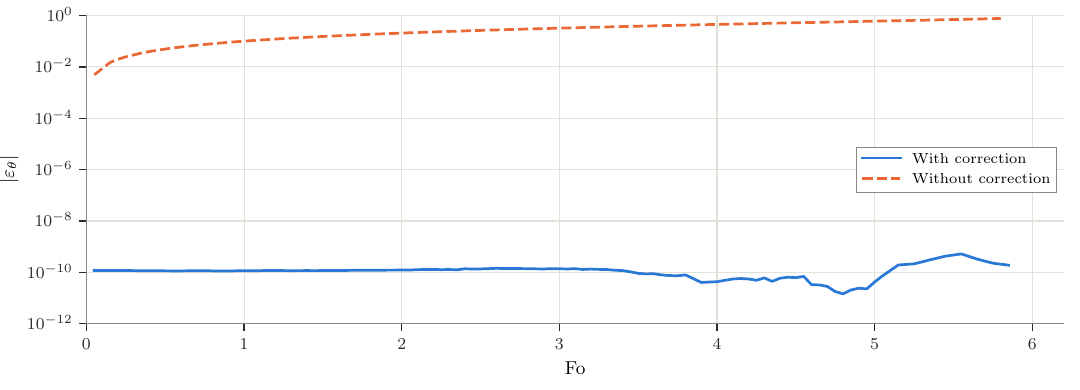}
    \caption{Absolute normalised residual of the liquid sensible-energy balance, $|\varepsilon_\theta|$, for the evaporating Nusselt film at $\delta_0/\Delta x_\mathrm{ini}=80$ with TPD weighting, with (solid line) and without (dashed line) the sensible-energy correction.}
    \label{fig:nusselt_energy_residual}
\end{figure}

\autoref{fig:nusselt_energy_residual} shows $|\varepsilon_\theta|$ at the finest resolution ($N=80$) with TPD weighting.
Without the correction, uniform mass removal under Eq.~\eqref{eq:uniform_mass} produces an excess sensible-energy loss of 0.48~J/m by $\mathrm{Fo}\simeq5.8$, or 78\% of the initial sensible energy.
With the correction, $|\varepsilon_\theta|$ remains below $6\times10^{-10}$ throughout.

The excess energy loss also lowers the conductive heat flux to the interface and therefore underestimates the evaporation rate.
At $\mathrm{Fo}\simeq5.8$, the liquid-mass error reaches 3.7\% of the initial mass without the correction, compared with 1.4\% with it.

\subsection{Wall--ullage thermal relaxation}

Transient heat exchange between the walls and ullage is assessed against the analytical lumped-capacitance solution.
Conservation of the system's total sensible energy is also evaluated.

\begin{figure}[htbp]
    \centering
    \begin{subfigure}{0.49\linewidth}
        \centering
        \includegraphics[width=\linewidth]{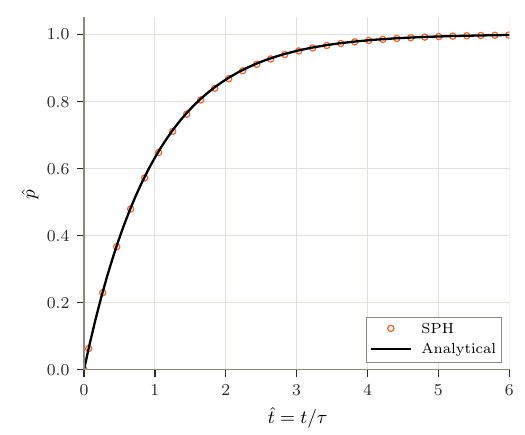}
        \caption{}
        \label{fig:wall_ullage_coupled_pressure}
    \end{subfigure}
    \begin{subfigure}{0.49\linewidth}
        \centering
        \includegraphics[width=\linewidth]{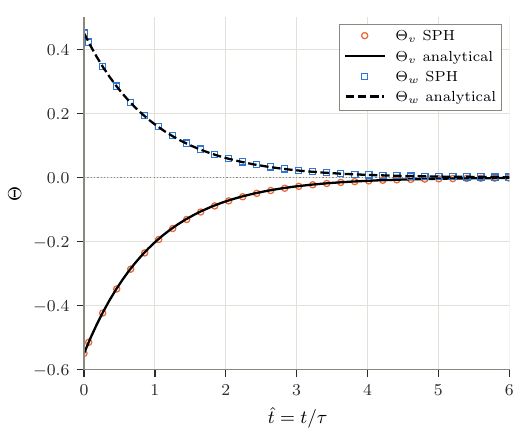}
        \caption{}
        \label{fig:wall_ullage_coupled_temp}
    \end{subfigure}
    \caption{Wall--ullage thermal relaxation: numerical results (symbols) and the analytical lumped-capacitance solution (black lines) versus dimensionless time, $\widehat t=t/\tau$. (a) Dimensionless ullage pressure, $\widehat p=(p_v-p_{v,0})/|p_{v,0}-p_{\mathrm{eq}}|$. (b) Dimensionless vapour temperature (orange circles) and mean wall temperature (blue squares), $\Theta=(T-T_{\mathrm{eq}})/(T_{w,0}-T_{v,0})$.}
    \label{fig:wall-ullage-coupling}
\end{figure}

\autoref{fig:wall-ullage-coupling} compares numerical and analytical predictions of ullage pressure and mean wall and vapour temperatures.
The numerical results closely track the analytical solution throughout the transient and approach the predicted equilibrium state.
The maximum absolute pressure error, normalised by the total pressure variation, is below 0.35\%.
The standard deviation of wall-particle temperatures peaks at approximately 0.3~K, less than 1\% of the initial wall--vapour temperature difference.
This supports the analytical model's assumption of a spatially uniform wall temperature.

The system's total sensible energy is $E(t)=m_wc_{p,w}\overline T_w(t)+m_vc_{v,v}\overline T_v(t)$.
The maximum absolute drift, $\max_t|E(t)-E(0)|$, is $2.15\times10^{-11}\%$ of the total energy exchanged between the walls and vapour, $E_{\mathrm{ex}}=m_wc_{p,w}(\overline{T}_{w,0}-T_{\mathrm{eq}})$.
Energy is therefore conserved to within accumulated double-precision round-off error.

\subsection{Closed-system thermodynamic relaxation}

This case assesses the transient approach to thermodynamic equilibrium, the accuracy of the predicted equilibrium state, and mass and energy conservation during phase change.

\begin{figure}[htbp]
    \centering
    \begin{subfigure}{0.49\linewidth}
        \centering
        \includegraphics[width=\linewidth]{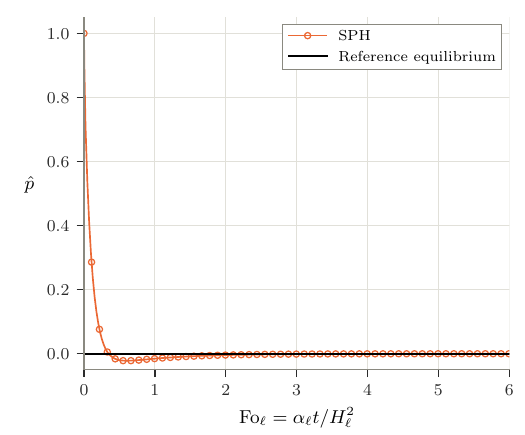}
        \caption{}
    \end{subfigure}
    \begin{subfigure}{0.49\linewidth}
        \centering
        \includegraphics[width=\linewidth]{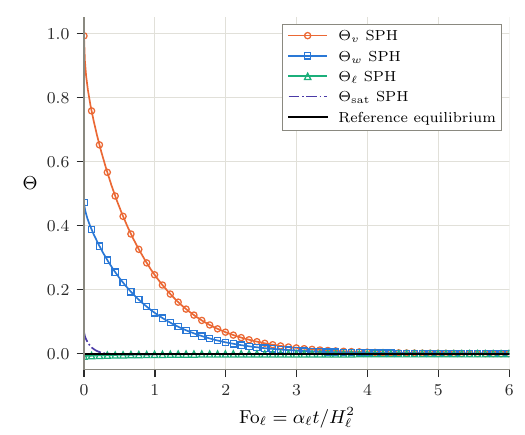}
        \caption{}
    \end{subfigure}
    \caption{Closed-system thermodynamic relaxation versus liquid Fourier number, $\mathrm{Fo}_\ell=\alpha_\ell t/H_\ell^2$. (a) Dimensionless ullage pressure, $\widehat p=(p_v-p_{v,\mathrm{eq}})/(p_{v,0}-p_{v,\mathrm{eq}})$. (b) Dimensionless vapour (orange circles), mean wall (blue squares), and mean liquid (green triangles) temperatures, $\Theta=(\overline{T}-T_{\mathrm{eq}})/(\overline{T}_{v,0}-\overline{T}_{\ell,0})$. The violet dash-dotted line shows the normalised saturation temperature, $T_{\mathrm{sat}}(p_v)$; black lines mark the reference equilibrium state.}
    \label{fig:closed_relax}
\end{figure}

\autoref{fig:closed_relax} shows the ullage pressure, vapour temperature, and mass-averaged liquid and wall temperatures over time.
The liquid accounts for approximately 98\% of the system's total heat capacity; accordingly, the equilibrium temperature is only 0.25~K above the initial mean liquid temperature.
The high wall--vapour heat-transfer coefficient couples the vapour temperature closely to that of the cooling dry walls.
The vapour and mean wall temperatures therefore approach equilibrium on a common characteristic timescale of approximately 7.1~s ($\mathrm{Fo}_\ell\approx0.8$).

The ullage pressure varies non-monotonically.
As the liquid surface cools, the pressure falls below its equilibrium value at $\mathrm{Fo}_\ell\approx0.34$, reaching a minimum 171~Pa below equilibrium ($\widehat p\approx-0.022$) at $\mathrm{Fo}_\ell\approx0.6$.
It then recovers as the liquid warms.

At equilibrium, the predicted mean liquid temperature and ullage pressure differ from the reference values, obtained from the global mass and energy balances, by $10^{-4}~\mathrm{K}$ and $0.3~\mathrm{Pa}$, respectively.
Total mass, $m_\ell+m_v$, is conserved to a relative error of $1.6\times10^{-13}$.
The maximum absolute energy drift, $\max_t|E(t)-E(0)|$, is $0.023~\mathrm{J/m}$, or 0.012\% of the latent energy associated with the net evaporated mass, $|m_{v,\mathrm{eq}}-m_{v,0}|\mathcal{L}_v$.
This residual indicates consistency between the sensible- and latent-energy balances during phase change.

\section{Data assimilation results}
\label{sec:validation_results}

The experiment of Section~\ref{sec:validation} is simulated in three steps.
First, the natural-convection correlations of Eq.~\eqref{eq:cryosyst_heat_transfer_correlations} are used without corrections at the reference resolution, $H_\ell/\Delta x_\mathrm{ini}=16$.
This simulation sets the baseline.
Second, the vapour-side heat-transfer coefficients are corrected with the data assimilation of Section~\ref{sec:vapor_closure}.
The baseline simulation supplies the inputs to the lumped ullage model, and the filter estimates the corrections that reconcile its predictions with the measured pressure and the reconstructed mean vapour temperature.
The simulation is then repeated at the same resolution with these corrections.
Finally, the same corrections are retained in simulations at $H_\ell/\Delta x_\mathrm{ini}=24$ and 32, to assess the sensitivity of the predictions to the particle resolution.

\subsection{Baseline predictions}
\label{sec:validation_corr}

\begin{figure}[htbp]
    \centering
    \begin{subfigure}{0.49\linewidth}
        \centering
        \includegraphics[width=\linewidth]{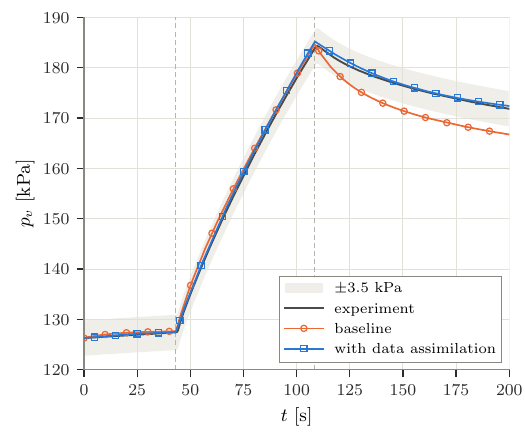}
        \caption{}
        \label{fig:n3_pressure}
    \end{subfigure}
    \begin{subfigure}{0.49\linewidth}
        \centering
        \includegraphics[width=\linewidth]{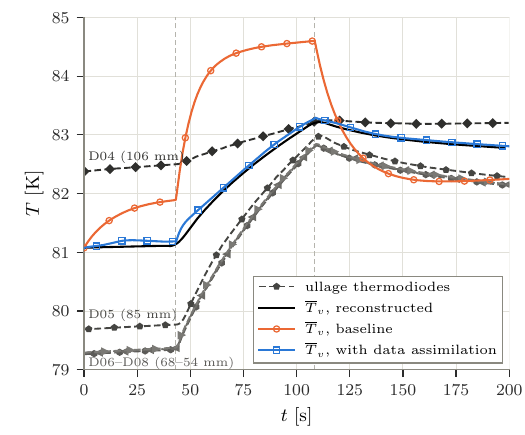}
        \caption{}
        \label{fig:n3_temperature}
    \end{subfigure}

    \begin{subfigure}{0.49\linewidth}
        \centering
        \includegraphics[width=\linewidth]{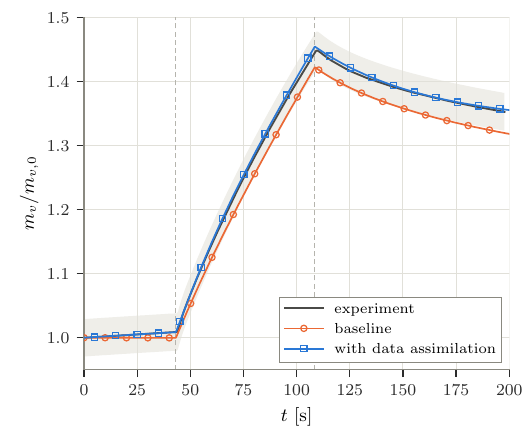}
        \caption{}
        \label{fig:n3_vapour_mass}
    \end{subfigure}
    \begin{subfigure}{0.49\linewidth}
        \centering
        \includegraphics[width=\linewidth]{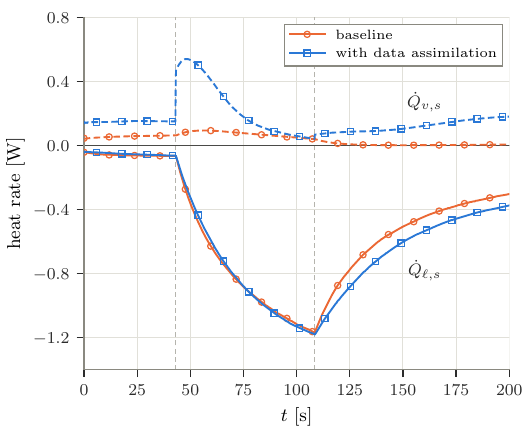}
        \caption{}
        \label{fig:n3_da_heat}
    \end{subfigure}
    \caption{Uncorrected and corrected predictions for case T11 at $H_\ell/\Delta x_\mathrm{ini}=16$.
    (a)~Ullage pressure $p_v$: measurement (grey line) with the $\pm3.5$~kPa transducer uncertainty (shaded band), baseline simulation (circles) and simulation with data assimilation (squares).
    (b)~Vapour temperature: ullage thermodiodes D04--D08 (dashed grey lines, with their height above the cavity floor), reconstructed mean vapour temperature $\overline T_v$ (solid black line), and $\overline T_v$ predicted by the baseline simulation (circles) and by the simulation with data assimilation (squares).
    (c)~Vapour mass normalised by its initial value, $m_{v,0}=2.48$~g, with the symbols of (a).
    The grey line is the mass inferred from the measured pressure, the reconstructed $\overline T_v$ and the simulated ullage volume, and the shaded band propagates the transducer uncertainty.
    (d)~Heat rates supplied to the interface by the liquid, $\dot Q_{\ell,s}$ (solid lines, negative when the liquid absorbs heat), and by the vapour, $\dot Q_{v,s}$ (dashed lines), with the symbols of (a).
    Their sum is $\mathcal{L}_v\dot m_{\mathrm{evap}}$, positive for evaporation.}
    \label{fig:n3_pressure_temperature}
\end{figure}

The baseline simulation is obtained by setting all the closure parameters of Eq.~\eqref{eq:htc_elu_map} to $\theta_j=0$, i.e. $h_j=h_j^{\mathrm{corr}}$.
It shows what the proposed solver predicts before the measurements are used to correct the heat-transfer coefficients.
Figure~\ref{fig:n3_pressure_temperature} compares these uncorrected predictions with the measured pressure, the reconstructed mean vapour temperature and the vapour mass inferred from both.

The predicted pressure closely follows the measurements during the self-pressurisation and active-pressurisation stages, with RMS errors of 0.42 and 1.29~kPa, respectively, within the transducer uncertainty of $\pm3.5$~kPa (Figure~\ref{fig:n3_pressure}).
By the end of the injection, the pressure peaks at 184.6~kPa against a measured 184.3~kPa.
The agreement during the injection is partly imposed, as the fraction $\chi_p$ of the injected gas that enters the ullage was selected on the measured pressure rise (Section~\ref{sec:validation}).
However, the mean vapour temperature is overpredicted during these stages, reaching 84.6~K at the end of the injection against a reconstructed 83.2~K (Figure~\ref{fig:n3_temperature}).
On the other hand, the vapour mass is underpredicted (Figure~\ref{fig:n3_vapour_mass}).
During self-pressurisation, the predicted mass remains nearly constant, whereas the inferred mass increases by about 1\%, which indicates net evaporation.
During active pressurisation, the increase in vapour mass is underestimated, which indicates excessive condensation.
Both discrepancies are consistent with an underestimated interfacial heat-transfer coefficient $h_{v,s}$.
The vapour transfers too little heat to the interface and remains too warm, while more vapour condenses.
The agreement in pressure during these two stages is therefore the result of compensating errors, as the vapour is too warm but its mass is too small.

During the relaxation, the pressure and temperature drops are overpredicted by 5.4~kPa and 1.9~K, respectively.
The predicted vapour mass, however, decreases at nearly the same rate as the inferred mass.
The excessive pressure drop is thus mainly due to excessive cooling of the vapour, which could be associated with an underestimated heat transfer from the warm lid.

The source of the baseline errors thus changes from one stage to the next, and cannot be identified from the pressure alone.
This motivates correcting the vapour-side coefficients separately in each stage, from both the measured pressure and the reconstructed mean vapour temperature.

\subsection{Predictions with data assimilation}
\label{sec:validation_data_assimilation}

\begin{figure}[htbp]
    \centering
    \begin{subfigure}{0.32\linewidth}
        \centering
        \includegraphics[width=\linewidth]{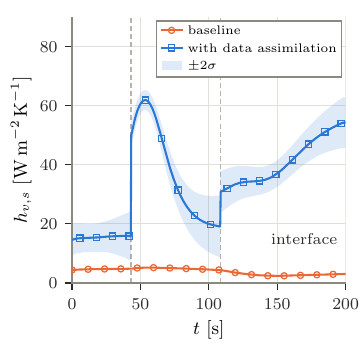}
        \caption{}
        \label{fig:n3_htc_interface}
    \end{subfigure}
    \begin{subfigure}{0.32\linewidth}
        \centering
        \includegraphics[width=\linewidth]{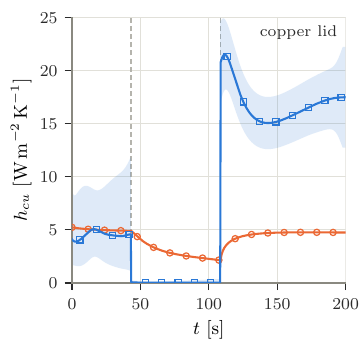}
        \caption{}
        \label{fig:n3_htc_lid}
    \end{subfigure}
    \begin{subfigure}{0.32\linewidth}
        \centering
        \includegraphics[width=\linewidth]{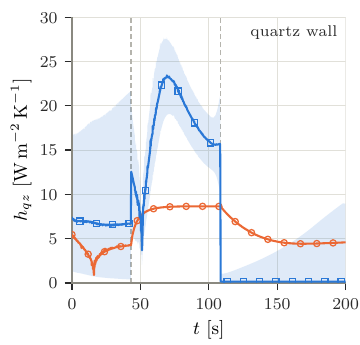}
        \caption{}
        \label{fig:n3_htc_quartz}
    \end{subfigure}
    \caption{Heat-transfer coefficients for case T11 at $H_\ell/\Delta x_\mathrm{ini}=16$, at (a)~the liquid interface, (b)~the copper lid and (c)~the quartz wall.
    Circles show the natural-convection correlations evaluated in the baseline simulation, and squares the coefficients applied in the simulation with data assimilation, with the $\pm2\sigma$ uncertainty of the estimates (shaded band).
    At the interface, $h_{v,s}(t)$ is the estimated coefficient; at the lid and quartz wall, the estimated factors multiply the correlations evaluated in this simulation.
    Dashed vertical lines delimit the pressurant injection.}
    \label{fig:n3_htc}
\end{figure}

The corrections estimated from the baseline simulation are introduced in a second coupled simulation at the same resolution.
Figure~\ref{fig:n3_htc} compares the coefficients applied in this simulation with those of the baseline.
This first iteration already brings the RMS errors over the entire record to 540~Pa for the pressure and 70~mK for the mean vapour temperature, below the observation standard deviations $\sigma_p=636$~Pa and $\sigma_T=0.1$~K prescribed in the filter.
The corrections are given below as the multiplicative factor $h_j/h_j^{\mathrm{corr}}$ averaged over each stage, with $h_j^{\mathrm{corr}}$ evaluated in the corrected simulation.

During self-pressurisation, the coefficients of the walls remain close to the correlations, with average factors of 0.9 for the lid and 1.3 for the quartz wall.
Conversely, and consistently with the baseline errors, the interfacial coefficient $h_{v,s}$ is increased by an average factor of 3.5.
The resulting additional heat transferred from the vapour to the interface drives evaporation, reducing the vapour-mass error at the end of the stage from 0.9\% to 0.01\% of the initial mass.
It also provides the cooling required by the vapour, reducing the RMS temperature error from 0.59 to 0.08~K.

During active pressurisation, the injected gas is warmer than the ullage, and a larger cooling of the vapour is required to match the reconstructed temperature.
The coefficient of the lid, which is also warmer than the vapour, is reduced to nearly zero.
The coefficients of the two colder surfaces are increased, with average factors of 3.2 for the quartz wall and 9.7 for the liquid interface.
The heat transferred to the interface becomes the largest contribution to the cooling of the vapour.
During the first 12~s of the injection, it exceeds the heat absorbed by the liquid and sustains evaporation, while the factor of $h_{v,s}$ rises to a peak of 14.7.
The heat absorbed by the liquid then becomes larger than the heat supplied by the vapour, as shown in Figure~\ref{fig:n3_da_heat}, and condensation begins.
Condensation is an additional source of cooling for the ullage, and the factor of $h_{v,s}$ decreases to about 6.
At the end of the injection, the vapour-mass error is reduced from 2.3\% to 1.0\% of the initial mass, and the temperature error from 1.40 to 0.07~K.

During the relaxation, the corrections of the wall coefficients are reversed, as the baseline simulation now overpredicts the cooling of the vapour.
The coefficient of the warm lid is increased by an average factor of 3.9, while that of the colder quartz wall is reduced to nearly zero.
The vapour thus receives more heat from the lid and loses almost none to the quartz wall.
Part of this heat is transferred to the interface, as $h_{v,s}$ is increased by an average factor of 12.5, and the net condensation is slightly smaller than in the baseline simulation.
At the end of the record, the temperature error is reduced from 0.53 to 0.03~K, and the pressure error from 5.1 to 0.5~kPa.
The vapour-mass error is reduced from 3.3\% to 0.4\% of the initial mass, and most of the difference in vapour mass between the two simulations is already present at the end of the injection.

The estimated coefficients are effective quantities of the lumped ullage model, and they should not be interpreted as physical heat-transfer coefficients.
They partly compensate for effects that this model does not resolve, such as the injection-driven currents and the thermal stratification.

\subsection{Sensitivity to particle resolution}
\label{sec:validation_convergence}

The corrections estimated at $H_\ell/\Delta x_\mathrm{ini}=16$ are retained at $H_\ell/\Delta x_\mathrm{ini}=24$ and 32, without repeating the data assimilation, to assess the sensitivity of the predictions to the spatial resolution.
The interfacial coefficient $h_{v,s}(t)$ is transferred directly, and the lid and quartz-wall coefficients through their multiplicative factors (Section~\ref{sec:vapor_closure}).

\autoref{tab:n3_convergence} reports the deviation of the three simulations from the experimental data.
At the finer resolutions, the RMS errors in pressure are 550 and 780~Pa.
Both are well within the transducer uncertainty of $\pm3.5$~kPa, although the second is larger than the standard deviation $\sigma_p=636$~Pa prescribed in the filter.
The RMS error in the mean vapour temperature is 60~mK, below $\sigma_T=0.1$~K.
The pressure differs mostly during the injection and the early relaxation.
The peak pressure decreases with refinement, from 185.2~kPa at $H_\ell/\Delta x_\mathrm{ini}=16$ to 183.4 and 182.8~kPa at $H_\ell/\Delta x_\mathrm{ini}=24$ and 32, respectively.
At the end of the relaxation, the pressures agree within 0.3~kPa across all resolutions.

\begin{table}[htbp]
\centering
\caption{Sensitivity of case T11 to the particle resolution, with the corrections estimated at $H_\ell/\Delta x_\mathrm{ini}=16$ retained at all resolutions.
$N$: number of particles; $\varepsilon_T$, $\varepsilon_p$: RMS errors of $\overline T_v$ and $p_v$ with respect to the reconstructed temperature and the measured pressure; $p_{v,\max}$: peak pressure (measured: 184.3~kPa); $E_\mathrm{inj}$, $E_\mathrm{rel}$: heat absorbed by the liquid during the injection and the relaxation; $m_c$: net condensed mass over the entire record; $\overline{A}_{\Gamma_\ell}$: time-averaged free-surface area.}
\label{tab:n3_convergence}
\footnotesize
\setlength{\tabcolsep}{3pt}
\begin{tabular}{@{}rrrrrrrrrr@{}}
\toprule
$H_\ell/\Delta x_\mathrm{ini}$ & $\Delta x_\mathrm{ini}$ [mm] & $N$ & $\varepsilon_T$ [mK] & $\varepsilon_p$ [Pa] & $p_{v,\max}$ [kPa] & $E_\mathrm{inj}$ [J] & $E_\mathrm{rel}$ [J] & $m_c$ [g] & $\overline{A}_{\Gamma_\ell}/(\pi R^2)$ \\
\midrule
16 & 2.81 & 47\,000 & 70 & 540 & 185.2 & 52.5 & 58.3 & 0.42 & 0.962 \\
24 & 1.87 & 146\,396 & 60 & 550 & 183.4 & 59.5 & 52.4 & 0.42 & 0.968 \\
32 & 1.41 & 362\,856 & 60 & 780 & 182.8 & 61.6 & 49.8 & 0.41 & 0.976 \\
\bottomrule
\end{tabular}
\end{table}

\begin{figure}[htbp]
    \centering
    \includegraphics[width=\linewidth]{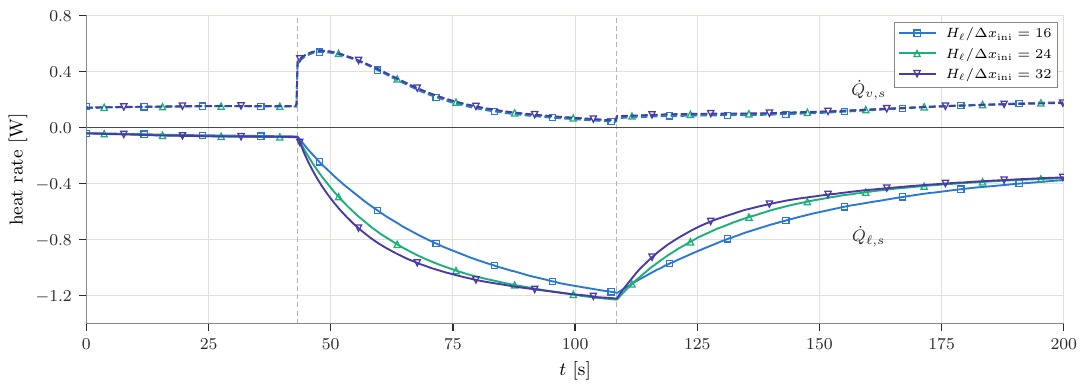}
    \caption{Heat rates supplied to the interface by the liquid, $\dot Q_{\ell,s}$ (solid lines), and by the vapour, $\dot Q_{v,s}$ (dashed lines), for case T11 at $H_\ell/\Delta x_\mathrm{ini}=16$ (squares), 24 (triangles) and 32 (inverted triangles).
    The corrections estimated at $H_\ell/\Delta x_\mathrm{ini}=16$ are used in the three simulations.}
    \label{fig:n3_conv_liquid}
\end{figure}

\autoref{fig:n3_conv_liquid} shows the contributions of the vapour and of the liquid to the heat transfer at the interface.
The vapour-side heat rate $\dot Q_{v,s}$ is largely insensitive to the resolution, as $h_{v,s}(t)$ is the same in the three simulations.
On the other hand, the liquid-side heat rate $\dot Q_{\ell,s}$ responds faster to the variations of $T_\mathrm{sat}$ as the particle spacing decreases.
This effect is associated with the thermal resistance $\Delta x_k/(2\kappa_\ell)$ of the interfacial Robin-type boundary condition (Section~\ref{sec:liquid_thermal_freesurface_bc}), which increases with the particle spacing and delays the response of $\dot Q_{\ell,s}$ to variations of the saturation temperature.
This delay can be estimated as the product of the resistance and the heat capacity per unit area of the free-surface particle layer, $\rho_\ell c_{p,\ell}\Delta x_k$, which gives $\tau_\mathrm{delay}=\Delta x_k^2/(2\alpha_\ell)$.
The delay is therefore 2.3 and 4 times shorter at $H_\ell/\Delta x_\mathrm{ini}=24$ and 32 than at 16.

The transient response of the liquid is thus sensitive to the resolution.
During the injection, the heat absorbed by the liquid, $E_{\mathrm{inj}}=-\int_{\mathrm{inj}}\dot Q_{\ell,s}\,\mathrm{d}t$, increases with refinement from 52.5 to 59.5 and 61.6~J.
This leads to a larger net condensation, and thus to a lower peak pressure.
During the relaxation, the same mechanism leads to a faster decrease of $|\dot Q_{\ell,s}|$.
The heat absorbed by the liquid, $E_{\mathrm{rel}}=-\int_{\mathrm{rel}}\dot Q_{\ell,s}\,\mathrm{d}t$, decreases with refinement from 58.3 to 52.4 and 49.8~J, and so does the net condensation.

By contrast, the overall exchanges of energy and mass are nearly insensitive to the resolution, since these two variations compensate each other.
The heat absorbed by the liquid over both stages varies by about 1\% across the three resolutions.
The net condensed mass over the entire record, $m_c=-\int\dot m_\mathrm{evap}\,\mathrm{d}t$, is 0.42, 0.42 and 0.41~g at $H_\ell/\Delta x_\mathrm{ini}=16$, 24 and 32, respectively.

Finally, the time-averaged free-surface area estimated with TPD remains within 4\% of the cavity cross-section at all resolutions, although free-surface clustering increases the number of detected particles by 38--48\%.

\section{Conclusions}\label{sec.conclusions}

A hybrid Lagrangian framework was developed to simulate slow, heat-flux-driven liquid--vapour phase change at deforming free surfaces.
The framework couples weakly compressible SPH for the liquid, including conjugate heat transfer at the walls, with a lumped thermodynamic model for the vapour.
An energy balance at the saturated interface determines the phase-change rate, while a conductive Robin-type boundary condition couples the interface to the liquid.
The resulting mass change is distributed uniformly among the liquid particles, maintaining a fixed number of equal-mass particles, while a corrective heat source preserves consistency in the sensible-energy balance.
The treatment is intended for regimes with small phase-change P\'eclet numbers and limited cumulative mass transfer relative to the total liquid mass.

The framework was verified against five benchmarks.
In an isothermal sloshing tank, the predicted free-surface elevation agreed with experimental measurements as closely as the arbitrary Lagrangian--Eulerian simulation.
The buoyancy-driven channel and non-evaporating falling-film cases reproduced their respective analytical velocity and temperature profiles.
Wall--ullage thermal relaxation followed the analytical lumped-capacitance solution.
In the closed-system relaxation case, the predicted equilibrium temperature and pressure were within $10^{-4}$~K and 0.3~Pa of the reference values, respectively.
The maximum energy drift was 0.012\% of the latent energy associated with net evaporation.
The sloshing and falling-film benchmarks showed that free-surface particle clustering must be accounted for: surface-particle density increased by about 60\% in both cases.
In the sloshing tank, the volume-based and kernel-support deficiency estimators overpredicted free-surface length by 51\% and 27\%, respectively, whereas the proposed tangential particle density (TPD) estimator reduced the mean error to 0.3\%.
In the evaporating film, only TPD weighting converged towards the reference solution, with an RMS liquid-mass error of 0.17\% of the initial mass at the finest resolution.
Omitting the sensible-energy correction caused a spurious energy loss equal to 78\% of the initial liquid sensible energy.

The framework was then applied to a liquid-nitrogen tank experiment involving self-pressurisation, active pressurisation, and thermal relaxation.
With standard natural-convection correlations, agreement with measured pressure during pressurisation masked compensating errors in vapour temperature and mass.
During thermal relaxation, the pressure drop was overpredicted by 5.4~kPa.
For this experimental case, an augmented extended Kalman filter was applied to the lumped-ullage model to estimate corrections to the vapour-side heat-transfer coefficients by jointly assimilating measured pressure and reconstructed mean vapour temperature.
After one assimilation iteration, RMS errors over the full record were 540~Pa for pressure and 70~mK for mean vapour temperature.
The estimated coefficients are effective parameters of the model and may partly compensate for unresolved thermal stratification and injection-induced circulation.
Their transferability to other operating conditions remains untested.
With the estimated corrections held fixed, spatial refinement revealed greater sensitivity in the transient response than in cumulative heat and mass transfer.
Refining from $H_\ell/\Delta x_\mathrm{ini}=16$ to 32 reduced peak pressure from 185.2 to 182.8~kPa, while net condensed mass remained between 0.41 and 0.42~g.
This transient sensitivity was attributed to the finite thermal resistance of the Robin-type boundary condition, which introduces a characteristic response time of order $\Delta x_k^2/(2\alpha_\ell)$.

Overall, this work provides a framework for investigating the interplay between liquid motion, wall heat transfer, thermal stratification, phase change, and tank pressurisation without explicitly resolving vapour flow.
Coupling it with data assimilation provides a means of estimating unresolved vapour-side heat-transfer effects from limited experimental measurements.
The liquid-nitrogen experiment also shows why pressure and temperature measurements should be considered together: agreement in pressure alone does not ensure accurate prediction of interfacial mass transfer.
Future work should improve the representation of the liquid thermal boundary layer and extend the ullage model to capture vapour thermal stratification.
Application to a broader range of cryogenic tank experiments, including sloshing conditions, would enable further assessment of vapour-side heat-transfer correlations.
A boiling model would extend the framework to phase change beyond the liquid free surface.

\section*{Data availability}
The experimental data used in this work are not owned by the authors and therefore cannot be deposited by them.
The tank and the experimental campaign are described in \citep{MARQUES_scaling,marques_physics_integrated_2026}.
The simulation results will be made available on request.

\section*{Declaration of generative AI and AI-assisted technologies in the manuscript preparation process}
During the preparation of this work the authors used Claude (Anthropic) and ChatGPT (OpenAI) in order to draft and reword parts of the text and to check its consistency.
After using these tools, the authors reviewed and edited the content as needed and take full responsibility for the content of the published article.

\section*{Acknowledgment}
The authors thank Pedro Marques and Francisco Monteiro for the data and clarifications on the experimental campaign, and Antonio Cantiani for the discussions on the numerical implementation and for the ALE sloshing simulation results.

S.A.A. was supported by the Flemish Agentschap Innoveren \& Ondernemen under the framework ``Fundamenteel onderzoek 2024-2025 in Klimaatverandering en Energietransitie'', under Grant No.~HBC.2023.0897. 

M.A.M. is supported by the European Research Council (ERC, grant agreement No.~101165479 RE-TWIST StG).
Views and opinions expressed are however those of the authors only and do not necessarily reflect those of the European Union or the European Research Council.
Neither the European Union nor the granting authority can be held responsible for them.

\appendix
\numberwithin{equation}{section}
\numberwithin{figure}{section}
\numberwithin{table}{section}
\section{Free-surface area estimation}
\subsection{Calibration of the kernel-deficiency weighting coefficient}
\label{app:area_calibration}

The coefficient $C_w$ in Eq.~\eqref{eq:kernel_weighted_area} is calibrated on a regular lattice with spacing $\Delta x_\mathrm{ini}$, uniform mass and density, and a planar free surface, where each free-surface particle represents an area $(\Delta x_\mathrm{ini})^{D-1}$.
The tangential contributions to the support deficiency cancel by symmetry, giving
\begin{equation}
    C_w=\frac{1}{\Delta x_\mathrm{ini}\,\|\boldsymbol\xi^{\mathrm{ref}}\|},
    \qquad
    \|\boldsymbol\xi^{\mathrm{ref}}\|=-(\Delta x_\mathrm{ini})^D
    \sum_{j\in\mathcal L^{-}}
    \frac{y_j}{r_j}
    \frac{\partial W}{\partial r}(r_j,h),
\end{equation}
where $\mathcal L^{-}$ is the set of lattice particles below the reference particle within its kernel support ($r_j<2h$), at a distance $r_j$ and a depth $y_j>0$.
For the Wendland $C^2$ kernel with $h=2\Delta x_\mathrm{ini}$, $\|\boldsymbol\xi^{\mathrm{ref}}\|\simeq0.6814/h$ for $D=2$ and $0.6921/h$ for $D=3$, hence $C_w\simeq1.468\,h/\Delta x_\mathrm{ini}$ and $1.445\,h/\Delta x_\mathrm{ini}$, respectively.

\subsection{Tangential particle density neighbour construction}
\label{app:tcd}

\begin{figure}[htbp]
    \centering
    \includegraphics[width=\linewidth]{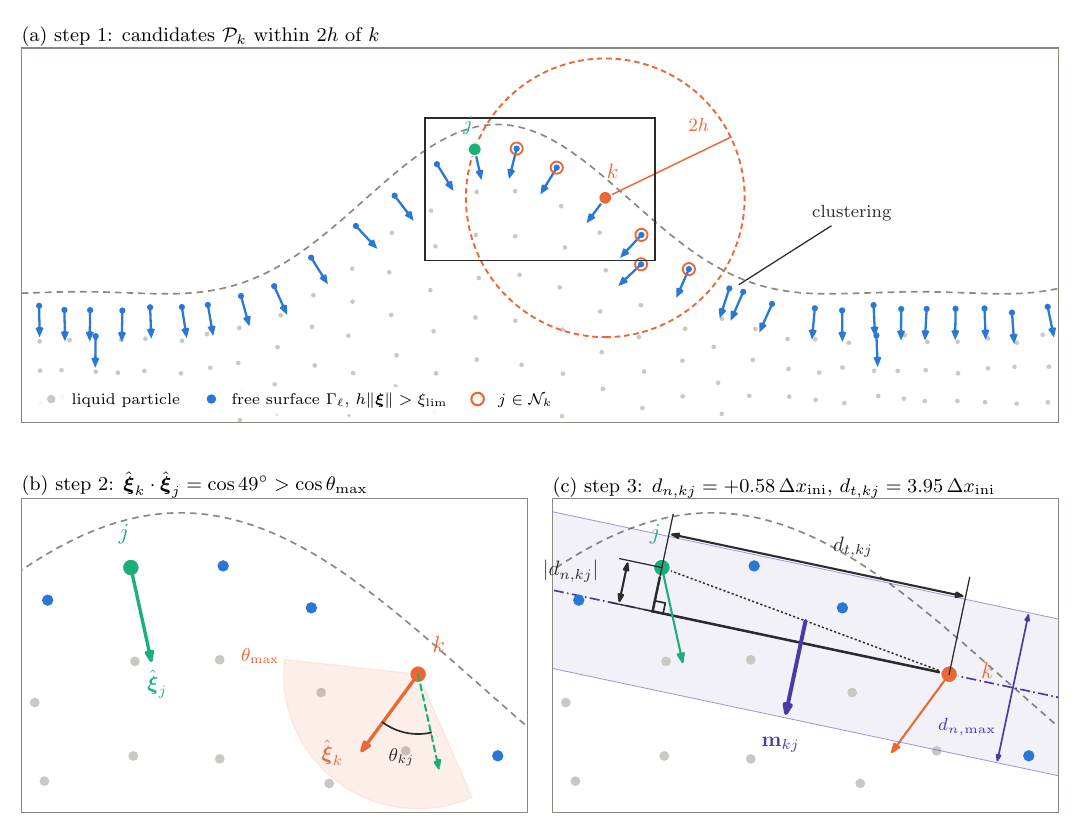}
    \caption{Construction of the tangential neighbour set $\mathcal N_k$ on a two-dimensional liquid block under a wave, with a non-uniform particle distribution and $h=2\Delta x_\mathrm{ini}$.
    (a) Free-surface particles with their unit support deficiency vectors $\hat{\boldsymbol\xi}$, kernel support of particle $k$, and retained neighbours $j\in\mathcal N_k$; the rectangle marks the region shown in (b) and (c).
    (b) Coherence gate, with the cone of half-angle $\theta_{\max}$ about $\hat{\boldsymbol\xi}_k$ and the angle $\theta_{kj}$ between $\hat{\boldsymbol\xi}_k$ and $\hat{\boldsymbol\xi}_j$.
    (c) Pair normal $\mathbf m_{kj}$, tangential and normal distances $d_{t,kj}$ and $|d_{n,kj}|$, and tangent slab $|d_{n,kj}|<d_{n,\max}$ (shaded).}
    \label{fig:tcd_construction}
\end{figure}

The neighbour set $\mathcal N_k$ and the tangential distances $d_{t,kj}$ entering Eq.~\eqref{eq:tcd_density} are constructed from the free-surface particles only, in three steps (\autoref{fig:tcd_construction}).

First, the candidate neighbours of particle $k$ are the free-surface particles within its kernel support, $\mathcal P_k=\{j\in\Gamma_\ell,\ j\neq k:\|\mathbf r_{kj}\|<2h\}$.
Second, a coherence gate retains only the pairs whose unit support deficiency vectors, $\hat{\boldsymbol\xi}_i=\boldsymbol\xi_i/\|\boldsymbol\xi_i\|$, are aligned within a maximum angle $\theta_{\max}$, $\hat{\boldsymbol\xi}_k\cdot\hat{\boldsymbol\xi}_j>\cos\theta_{\max}$.
This prevents the inclusion of particles on opposite sides of a thin liquid sheet, which would artificially increase the local tangential particle density and underestimate the effective area.
Third, the local interface normal and the normal and tangential distances of each retained pair are calculated as
\begin{equation}
    \mathbf m_{kj}=\frac{\hat{\boldsymbol\xi}_k+\hat{\boldsymbol\xi}_j}{\|\hat{\boldsymbol\xi}_k+\hat{\boldsymbol\xi}_j\|},
    \qquad
    d_{n,kj}=\mathbf r_{kj}\cdot\mathbf m_{kj},
    \qquad
    d_{t,kj}=\sqrt{\|\mathbf r_{kj}\|^2-d_{n,kj}^2},
\end{equation}
and the neighbour set keeps the particles close to the local tangent plane of $k$,
\begin{equation}
    \mathcal N_k=\left\{\, j\in\mathcal P_k \;:\; \hat{\boldsymbol{\xi}}_k \cdot \hat{\boldsymbol{\xi}}_j > \cos\theta_{\max},\ |d_{n,kj}|<d_{n,\max} \,\right\}.
\end{equation}
The frame is symmetric in $(k,j)$, so that each pair contributes the same weight to $n_{s,k}$ and $n_{s,j}$.

The surface kernel $W_{D-1}$ is the Wendland $C^2$ kernel in $D-1$ dimensions, which for $D=2$ reads
\begin{equation}
    W_1(r,h_s)=\frac{5}{8h_s}\left(1-\frac{q}{2}\right)^3\left(\frac{3}{2}q+1\right),\qquad q=\frac{r}{h_s}<2.
\end{equation}
The self-contribution $W_{D-1}(0,h_s)$ in Eq.~\eqref{eq:tcd_density} ensures a finite area for an isolated free-surface particle, e.g.\ $A^{\mathrm{eff}}_k=1.6\,h_s$ for $D=2$.
The support $2h_s$ of the surface kernel must fit within the cutoff radius $2h$ of the SPH neighbour list, which imposes $h_s\leq h$.

In this work, $h_s=h$, $d_{n,\max}=\Delta x_\mathrm{ini}$ and $\theta_{\max}=60^\circ$, which rejects opposite-facing pairs but not the ordinary curvature of a wave.
On a regular lattice with a planar free surface and $h=2\Delta x_\mathrm{ini}$, Eq.~\eqref{eq:tcd_area} gives $A^{\mathrm{eff}}_k/(\Delta x_\mathrm{ini})^{D-1}=0.9990$ for $D=2$ and $0.9988$ for $D=3$.

\section{Reference solutions for the verification cases}
\label{app:verification_references}

\subsection{Evaporating Nusselt film}
\label{app:nusselt_reference}

Evaporation starts at $t=0$ with film thickness $\delta_0$ and the linear temperature profile of Section~\ref{sec:nusselt_film}, $T(y,0)=T_h-\Delta T\,y/\delta_0$.
The liquid temperature satisfies the one-dimensional heat equation for $0<y<\delta(t)$, with $T(0,t)=T_h$ and $T(\delta(t),t)=T_{\mathrm{sat}}$.
The conductive flux from the liquid and the constant vapour-side flux $q''_{v,s}=h_{v,s}(\overline T_v-T_{\mathrm{sat}})$ determine the interface recession rate.
On the fixed interval $\xi=y/\delta(t)\in[0,1]$, the two equations read
\begin{equation}
\left.\frac{\partial T}{\partial t}\right|_{\xi}=\frac{\alpha_\ell}{\delta^2}\frac{\partial^2T}{\partial\xi^2}+\frac{\xi}{\delta}\frac{d\delta}{dt}\frac{\partial T}{\partial\xi},
\qquad
-\rho_\ell\mathcal L_v\frac{d\delta}{dt}=-\frac{\kappa_\ell}{\delta}\left.\frac{\partial T}{\partial\xi}\right|_{\xi=1}+q''_{v,s}.
\label{eq:film_1d_heat}
\end{equation}
They are discretised with second-order finite differences on 200 equal intervals and advanced together using a variable-order backward differentiation formula with relative tolerance $10^{-9}$.
Refining the grid to 400 intervals changes the normalised liquid mass, $m_\ell/m_{\ell,0}=\delta/\delta_0$, by less than $10^{-6}$.

\subsection{Wall--ullage thermal relaxation}
\label{app:wall_ullage_reference}

The wall and the vapour are treated as two homogeneous bodies of thermal capacities $\mathcal C_w=m_wc_{p,w}$ and $\mathcal C_v=m_vc_{v,v}$, exchanging heat through the total exposed wall area $A_{\Gamma_{w,v}}$,
\begin{equation}
    \mathcal C_w\frac{\mathrm d\overline T_w}{\mathrm dt}
    =-h_{w,v}A_{\Gamma_{w,v}}\left(\overline T_w-\overline T_v\right)
    =-\mathcal C_v\frac{\mathrm d\overline T_v}{\mathrm dt},
\end{equation}
where $\overline T_w$ is the mean wall temperature and $m_w$ the total solid mass.
The conservation of the total thermal energy gives the equilibrium temperature, and the decay of $\overline T_w-\overline T_v$ gives the relaxation time,
\begin{equation}
    T_{\mathrm{eq}}=\frac{\mathcal C_wT_{w,0}+\mathcal C_v\overline T_{v,0}}{\mathcal C_w+\mathcal C_v},
    \qquad
    \tau=\frac{\mathcal C_w\,\mathcal C_v}{h_{w,v}A_{\Gamma_{w,v}}(\mathcal C_w+\mathcal C_v)}.
\end{equation}

\bibliography{cas-refs}

\end{document}